\documentclass[sigconf]{acmart}

\AtBeginDocument{%
  }

\copyrightyear{2027}
\acmYear{2027}
\setcopyright{cc}
\setcctype{by}
\acmConference[KDD '27]{Proceedings of the 33rd ACM SIGKDD Conference on Knowledge Discovery and Data Mining V.1}{August 01--05, 2027}{San Jose, CA, USA}
\acmBooktitle{Proceedings of the 33rd ACM SIGKDD Conference on Knowledge Discovery and Data Mining V.1 (KDD '27), August 01--05, 2027, San Jose, CA, USA}
\acmDOI{10.1145/3862868.3871308}
\acmISBN{979-8-4007-3134-1/2027/08}

\usepackage{xcolor}
\usepackage{tikz}
\usetikzlibrary{shapes.geometric}
\usepackage{listings}
\usepackage{enumitem}
\usepackage{xspace}
\usepackage{algorithm}
\usepackage[noend]{algpseudocode}
\usepackage{subfig}
\usepackage{amsthm}

\newcommand{\Stars}[2][fill=black,draw=lightgray]{%
\begin{tikzpicture}[baseline=-0.35em,#1]
\foreach \X in {1,...,3}{
\pgfmathsetmacro{\xfill}{min(1,max(1+#2-\X,0))}
\path (\X*1.1em,0)
node[star,draw,star point height=0.25em,minimum size=1em,inner sep=0pt,
path picture={
\fill (path picture bounding box.south west)
rectangle ([xshift=\xfill*1em]path picture bounding box.north west);
}]{};
}
\end{tikzpicture}
}

\setlist[itemize]{leftmargin=*}
\setlist[enumerate]{leftmargin=*}

\definecolor{codegreen}{rgb}{0,0.6,0}
\definecolor{codeblue}{rgb}{0,0,0.8}
\definecolor{gray}{rgb}{0.5,0.5,0.5}
\definecolor{codepurple}{rgb}{0.6,0,0.6}

\newcommand\zl[1]{\textcolor{purple}{{zl: #1}}}
\newcommand\yuz[1]{\textcolor{colora}{$\{$Yu: #1$\}$}}

\providecommand{\FullVersionURL}{https://arxiv.org/abs/ARXIV_ID}

\lstdefinestyle{mystyle}{
language=Python,
basicstyle=\ttfamily\small,
keywordstyle=\color{codeblue}\bfseries,
commentstyle=\color{codegreen},
numberstyle=\scriptsize\color{gray},
numbers=left,
numbersep=8pt,
frame=lines,
framerule=0.5pt,
rulecolor=\color{black},
xleftmargin=14pt,
framexleftmargin=11pt,
breaklines=true,
tabsize=2,
showstringspaces=false
}

\def\system{\textnormal{\textsc{Eagle}}\xspace}

\def\pp{\mathcal{P}}

\def\cc{\mathcal{C}}

\def\Rcal{\mathcal{R}}
\def\Rbb{\mathbb{R}}

\def\adjmat{\mathsf{A}}

\def\l{\langle}
\def\r{\rangle}

\def\Mbb{\mathbb{M}}

\def\Zbb{\mathbb{Z}}

\def\Asf{\mathsf{A}}

\def\Xsf{\mathsf{X}}

\def\Zsf{\mathsf{Z}}
\def\Hsf{\mathsf{H}}

\def\vertex{\mathcal{V}}

\def\numnode{|\vertex|}

\definecolor{colora}{rgb}{0.7,0.2,0.45}

\newcommand{\myparagraph}[1]{\vspace{2pt}\noindent\textbf{#1}}

\def\aggfun{\mathsf{agg}}

\usepackage{multirow}
\usepackage{adjustbox}
\usepackage{graphicx}
\usepackage{float}
\usepackage[most]{tcolorbox}
\tcbset{
  colback=white,
  colframe=black,
  boxrule=0.5pt,
  arc=0pt,
  outer arc=0pt,
  left=6pt,
  right=6pt,
  top=4pt,
  bottom=4pt,
}

\begin{document}


\title{EAGLE: Scalable Privacy-Preserving Graph-based Anomaly Detection with Practical Cross-silo Partitioning}

\settopmatter{authorsperrow=5}

\author{Chenang Li}
\affiliation{%
  \institution{UC Irvine}
  \city{Irvine}
  \state{CA}
  \country{USA}
}
\email{chenangl@uci.edu}

\author{Yu Zheng}
\affiliation{%
  \institution{UC Berkeley}
  \city{Berkeley}
  \state{CA}
  \country{USA}
}
\email{yu.zheng@berkeley.edu}

\author{Tianyi Liu}
\affiliation{%
  \institution{UIUC}
  \city{Urbana}
  \state{IL}
  \country{USA}
}
\email{tianyi28@illinois.edu}

\author{Yupeng Zhang}
\affiliation{%
  \institution{UIUC}
  \city{Urbana}
  \state{IL}
  \country{USA}
}
\email{zhangyp@illinois.edu}

\author{Zhou Li}
\affiliation{%
  \institution{UC Irvine}
  \city{Irvine}
  \state{CA}
  \country{USA}
}
\email{zhou.li@uci.edu}

\renewcommand{\shortauthors}{Li et al.}

\begin{abstract}
Graph-based anomaly detection (GAD) is critical for high-stake applications like financial fraud detection and network intrusion detection. 
However, the graph data involved often contains sensitive relational patterns (e.g., transaction networks, communication topologies) that risk exposing private interactions when processed by conventional detection systems. To address the privacy concerns in GAD applications, we introduce \system, an end-to-end framework for privacy preserving GAD computations using secure multiparty computations (MPC). \system provides a PyTorch-style user-friendly front-end to implement various GAD computations. Various MPC protocols are encapsulated under the front-end, with optimizations and generalizations based on data partitioning in GAD applications to reduce the overhead. GPU acceleration is further utilized to improve the performance of \system. 

Thorough experimental evaluations show that \system can efficiently support multiple GAD tasks, including both the training and the inference of node classifications and edge classifications on different settings of partitioning. To train a graph convolutional network (GCN) for node classifications on a large graph with 12K nodes and 520K edges, \system only takes more than one hundred seconds per epoch to execute over 10 parties. \system demonstrates substantial efficiency improvements over prior work such as CoGNN, while providing stronger privacy guarantees and supporting more complicated GAD computations.


    
\end{abstract}

\keywords{graph anomaly detection, secure multiparty computation, privacy-preserving machine learning, cross-silo graph learning} 

\ccsdesc[500]{Security and privacy~Cryptography}
\ccsdesc[500]{Computing methodologies~Machine learning}

\maketitle

\section{Introduction}\label{sec:intro}


Graph-based anomaly detection (GAD) \cite{10.1007/s10618-014-0365-y} powered by Graph Neural Networks (GNNs)~\cite{kipf2017semi, xu2018how}  plays a vital role for applications like fraud detection \cite{NEURIPS2022_8f1918f7,10.1145/3340531.3411903}, cybersecurity \cite{7083539}, and social network analysis \cite{10.1007/978-3-319-23528-8_17}, where the identification of unusual patterns or behaviors within graph-structured data has paramount implications. 
GAD often utilizes privacy-sensitive data, including personal details, financial records, and health-related information, all of which carry considerable risks if not properly protected \cite{ccs/ZouLSLXX24, 10.1145/3606274.3606280, article1}.
Likewise, analyzing financial transactions can expose an individual’s spending habits and personal financial situations, which many would prefer to keep confidential. 

\begin{table*}[ht]
\centering
\caption{Comparison to Prior MPC-graph Works.
}
\label{tab:comparison_summary}
    \setlength\tabcolsep{3pt}
\begin{tabular}{l|c|c|c|c|c|c|c}
\hline
\textbf{Frameworks} & \# \textbf{Party}  & \textbf{GNN} & \textbf{GAD Models} &  \textbf{Graph Protection} &\textbf{Efficiency} &\textbf{Partition}&\textbf{Language}  \\ \hline
\textbf{GraphSC \cite{7163037}} & $2$ & \textsf{X} & \textsf{X} &Full  & \Stars{1}&-& Java \\ \hline
\textbf{CoGNN \cite{ccs/ZouLSLXX24}}  &$2,3,\ldots,n$ & $\surd$ &\textsf{X} & Partial & \Stars{2}&Horizontal& C++, Python\\ \hline
\textbf{Grace \cite{zheng2025virgos}} &$2$ &$\surd$ & \textsf{X}& Full&\Stars{3} & Vertical& Python (TensorFlow) \\ \hline
\textbf{RingSG \cite{cryptoeprint:2025/1209}} &$3,\ldots,n$&\textsf{X} & \textsf{X}& Partial& \Stars{2} &Horizontal &C++, Python\\ \hline
\textbf{\system} & $2,3,\ldots,n$&$\surd$ &$\surd$ & Full& \Stars{3} &Both&Python (PyTorch) \\ \hline
\end{tabular}
\end{table*}

Secure multiparty computation (MPC) appears to offer a natural
solution: the parties jointly train or execute a GAD model while
keeping their inputs and intermediate representations private.
Realizing this goal efficiently, however, is difficult for three
reasons. First, the generic private-learning systems ignore graph
sparsity and ownership, incurring high communication overhead for large graphs. Second, practical GAD deployments exhibit different
data partitioning and trust structures, while existing systems often focus on one particular setting. Third, static node classification is the default mode for the prior MPC-graph systems, while other popular modes like temporal edge classification are not supported.

\myparagraph{Our contributions.}
To fill this gap, we propose a new MPC framework \system that supports scalable privacy-preserving GAD with multiple graph and data owners. \system's design follows the deployment requirements of cross-silo GAD, as described in Section \ref{sec:motivation}. 
To our best knowledge, no prior work develops efficient MPC systems tailored for GAD, for both edge- and node-level GAD applications. Our contributions include:
\begin{itemize}[leftmargin=*]
    
    \item \textbf{Partition-aware secure graph execution.} 
    We identify horizontal graph partitioning and vertical feature
    partitioning as two practical cross-silo GAD settings and develop
    \texttt{DecomAssem}, a decompose-and-assemble transformation that
    exploits the native ownership of graph blocks and features.
    \texttt{DecomAssem} replaces a monolithic multiparty graph multiplication
    with local plaintext products and one sparsity-aware pairwise
    products per feature owner, followed by secure assembly into
    $n$-party shares.

    \item \textbf{Multi-silo composition of sparse graph protocols.}
    We compose Grace~\cite{zheng2025virgos}'s two-party sparse matrix multiplication with
    pairwise-to-multiparty share conversion, enabling protected GNN
    training and inference across an arbitrary number of data owners.
    Unlike prior collaborative graph systems that expose cross-party
    edges to endpoint organizations, \system protects cross-silo
    topology under the non-collusion assumptions in Section 3. 


    \item \textbf{Private operators for temporal and edge-level GAD.}
    \system supports static node detection and temporal edge detection
    through private GCN, GIN, GRU, edge-selection, and decoding
    operators. We design a low-round private sigmoid specialized for
    repeatedly invoked GRU gates. 
    


    \item \textbf{End-to-end system and evaluation.} 
    We implement \system as a PyTorch-style extension to CrypTen with
    private sparse tensors, autograd support, GPU-native pairwise
    communication, cached graph decompositions, Adam optimizer over ring, etc.
    Across seven  graph datasets, two partitioning modes, node- and edge-level tasks, and up to ten data owners, \system is 18.8--20.6$\times$ faster than dense CrypTen, is 1.5--6.1$\times$ faster than CoGNN on their common workloads, and provides 1.4--4.3$\times$ GPU speedups, while preserving similar utility as plaintext GAD setups.

\end{itemize}

For reproducibility, we provide the source code and execution instructions in a \href{https://github.com/uci-dsp-lab/EAGLE-MPC}{GitHub repository}\footnote{\url{https://github.com/uci-dsp-lab/EAGLE-MPC}}.

\subsection{Related Works} 
\label{subsec:related}


Here we briefly overview the closely related MPC-graph systems.
GraphSC~\cite{7163037} developed a vertex-centric abstraction with oblivious sorting, propagation and aggregation, but not for GNN or GAD. 
CoGNN~\cite{ccs/ZouLSLXX24} introduces private message passing and the DispatchCollect scheme for distributed GNN computation, while RingSG~\cite{cryptoeprint:2025/1209} improves this approach using three-party computation. Grace~\cite{zheng2025virgos} provides sparsity-aware two-party GNN computation with full graph protection.
None of these systems meet the practical requirements of GAD and we elaborate the issues below. 





\begin{itemize}
    \item \textbf{Graph leakage.} 
    CoGNN and RingSG assume inter-party edges are public and distribute subgraph data among servers, risking leakage under collusion.

 \item \textbf{Partitioning and number of parities.} 
    GAD entails various partitioning scheme as elaborated in Section~\ref{sec:motivation}, but CoGNN only supports horizontal partitioning (each party owns a subgraph). Supporting $n$-party partitioning with large $n$ also introduces high overhead as $O(|\mathcal{V}|^2)$ computations might happen between all pairs of parties.
    
    
    \item \textbf{Support of GAD functionalities.} 
        GraphSC and RingSG lack direct GNN support, 
        while CoGNN and Grace leave important GAD functionality unaddressed. For example, CoGNN is restricted to node classification and lacks the MPC protocols needed for edge classification (e.g., detecting fraudulent transactions). 
\end{itemize}

\system addresses the aforementioned issues, including a \textit{unified} PyTorch-style interface to support end-to-end GAD development.
Table~\ref{tab:comparison_summary} summarizes the comparison with prior work. Additional related works are presented in Appendix~\ref{app:related}. 


\section{Background}


\subsection{Graph Neural Networks}
\label{subsec:gnn}

Let $\mathcal{G} = \{\mathcal{V}, \Asf, \Xsf\}$ be a graph with $N$ nodes, adjacency matrix $A \in \mathbb{R}^{N \times N}$, and a feature matrix $\Xsf \in \mathbb{R}^{N \times d}$. The set of edges can be written as $\mathcal{E}=\{(v_i, v_j)\}$ where $\Asf_{ij} > 0$. The $i$-th row vector $\mathbf{x}_i = \Xsf(i,:)$ is the $d$-dimensional feature of node $v_i$. 
A GNN layer computes $\Zsf = \aggfun(\Xsf, \Asf) \cdot W$ and $\Xsf' = \sigma(\Zsf)$ where $\aggfun()$ aggregates neighborhood information, $W$ contains learnable weights, and $\sigma$ is an activation function. For GCN $\aggfun(\Xsf,\Asf)=\hat{\Asf}\Xsf$, where $\hat{\Asf}=\tilde D^{-1/2}(\Asf+I)\tilde D^{-1/2}$ and $\tilde D_{ii}=\sum_j(\Asf_{ij}+I)$. The result $\Xsf'$ becomes the input to the next layer, and the final node embeddings are decoded for downstream tasks such as anomaly detection.

\subsection{Multiparty Computations}\label{subsec:mpc-prelim}

Secure multiparty computations (MPC) enable multiple parties to jointly compute a function $f$ over their inputs, without revealing anything beyond the output of the function. 

\myparagraph{Secret Sharing.} We use MPC protocols based on additive secret sharing. A value $x\in \Zbb$ is shared among parties where total bit-length is $64$ and $\Zbb$ is a ring with $2^{64}$ elements. The floating-point values are encoded to be fixed-point numbers~\cite{sp/MohasselZ17}.
With $l_D$ fractional bits, multiplication is followed by truncating the lowest $l_D$ bits to restore the fixed-point scale.
For 2-party sharing, one party $\pp_0$ holds the share $\l x\r _0\in\Zbb $, while the other party $\pp_1$ holds the share $\l x\r_1\in\Zbb$ such that $x = \l x\r_0 + \l x\r_1$. For $n$-party sharing, each party $\pp_i$ holds $\l x\r_i$ such that $x=\sum_{i=0}^{n-1} \l x\r_i$. We write $\l x\r\leftarrow\mathrm{Share}^k(x)$ and $x\leftarrow\mathrm{Open}^k(\l x\r)$ for sharing and reconstruction among $k\in\{2,n\}$ parties.


\myparagraph{MPC sub-protocols.} We build \system atop the CrypTen ~\cite{neurips/crypten2020} which is an open-source research platform that provides ``PyTorch-like'' interfaces and secret-sharing protocols for general machine-learning operations on encrypted data. 
We define the ideal functionalities of the sub-protocols we use from existing work below. The corresponding cryptographic realizations either follow prior work or are presented in later sections.
\begin{itemize}


    \item $\mathcal{F}_{\mathrm{SMM}}$: Given a sparse matrix $\adjmat $ by one party and the 2-party shares of $\mathsf{X} $, 
    it reconstructs $\mathsf{X}$ by $\mathrm{Open}^2()$ on every element, computes $\adjmat \cdot \mathsf{X}$ and shares the result to two parties via $\mathrm{Share}^2()$. 

    \item $\mathcal{F}_{\mathrm{Conv}}$: Given 2-party shares of a matrix $\mathsf{X}$, it reconstructs the matrix by $\mathrm{Open}^2()$, and shares it to $n$ parties by $\mathrm{Share}^n()$.
    
    \item $\mathcal{F}_{\mathrm{Mult}}$: Given $n$-party shares of matrices $\mathsf{X}$ and $\mathsf{Y}$,
    it reconstructs the matrices $\mathsf{X},\mathsf{Y}$ by $\mathrm{Open}^n()$ on every element, computes $\mathsf{X}\cdot \mathsf{Y}$ and shares the result to $n$ parties via $\mathrm{Share}^n()$.

    \item $\mathcal{F}_{\mathrm{ReLU}}$: Given the $n$-party shares of matrix $\mathsf{X}$, 
    it reconstructs $\mathsf{X}$, computes $\mathrm{ReLU}(\mathsf{X})$ element-wise, and shares the result to $n$ parties.


    \item $\mathcal{F}_{\mathrm{Softmax}}$: Given the $n$-party shares of matrix $\mathsf{X}$, 
    it reconstructs $\mathsf{X}$, computes $\mathrm{Softmax}(\mathsf{X})$ row-wise, and shares the result to $n$ parties.


\end{itemize}

\section{Partitions and Assumptions}
\label{sec:motivation}







Graph-based anomaly detection (GAD) has demonstrated its value in detecting fraud, scam and cyber-attacks with real-world deployment in finance~\cite{mastercard,tigergraph,bai-graph}, health~\cite{article1} and security sectors~\cite{dong2023we}. One prominent example is MasterCard~\cite{mastercard}, which detects card fraud by analyzing the graph representation between cards and merchants.  For more effective anomaly detection like fraud detection, data sharing among organizations turns out to be quite valuable: e.g., 7 banks within UK agreed to share customer data with the National Crime Agency (NCA) to detect money laundering~\cite{bank-collaborate}. Yet, there are concerns that sharing customer data would violate privacy regulations like European's GDPR~\cite{bank-collaborate}. We aim to address the privacy concerns/risks of data sharing while enabling more effective GAD in this work.

\begin{figure}[t]
    \centering
	   \subfloat[Horizontal Partitioning]{
	 	\hspace{0.38cm}
		\includegraphics[width = 0.365\textwidth]{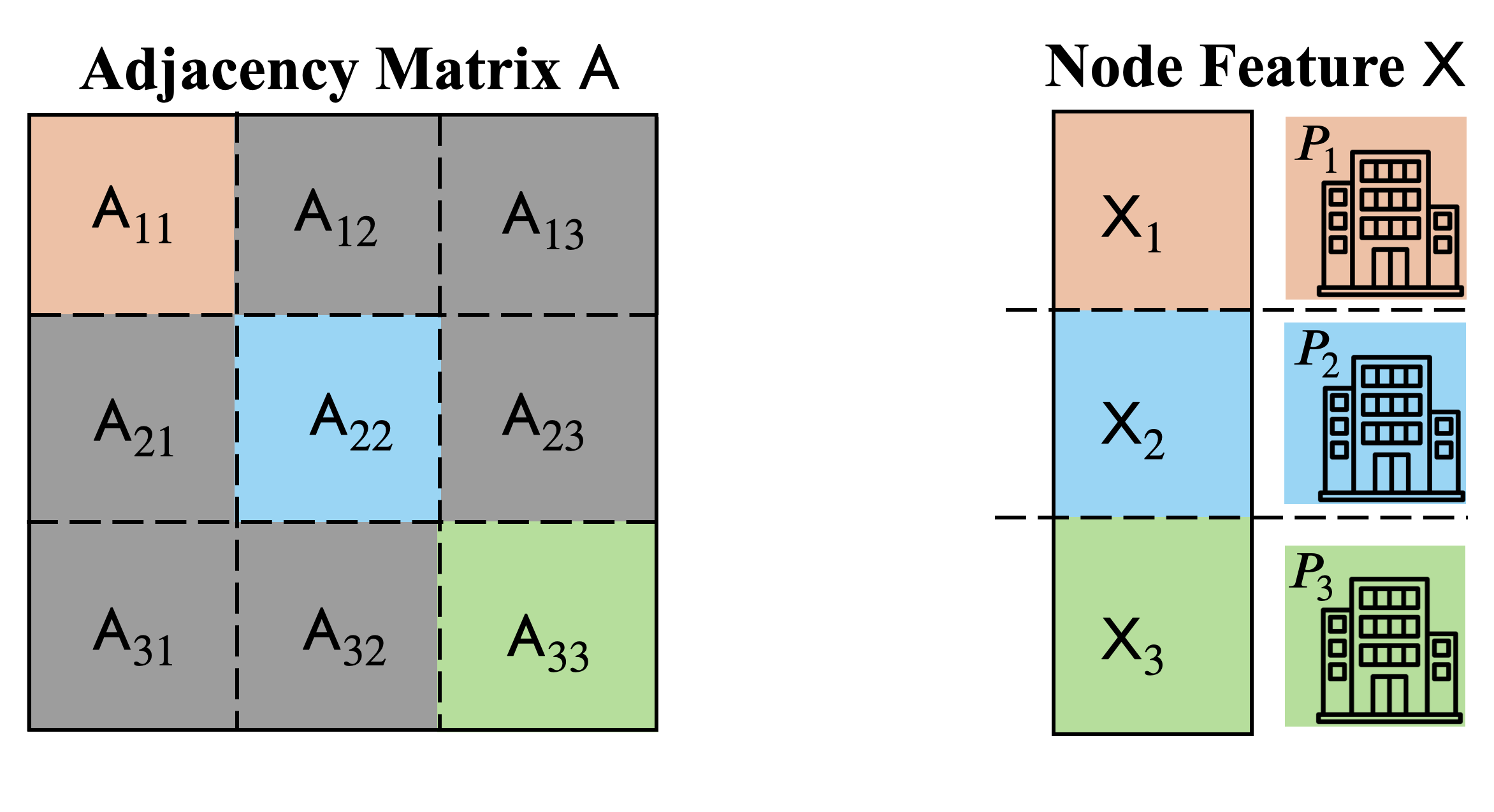}
		\label{fig:horizontal_part}
		}
        \hspace{8mm}\\
	\subfloat[Vertical Partitioning]{
	 	  \hspace{0.3cm}
		\includegraphics[width =  0.36\textwidth]{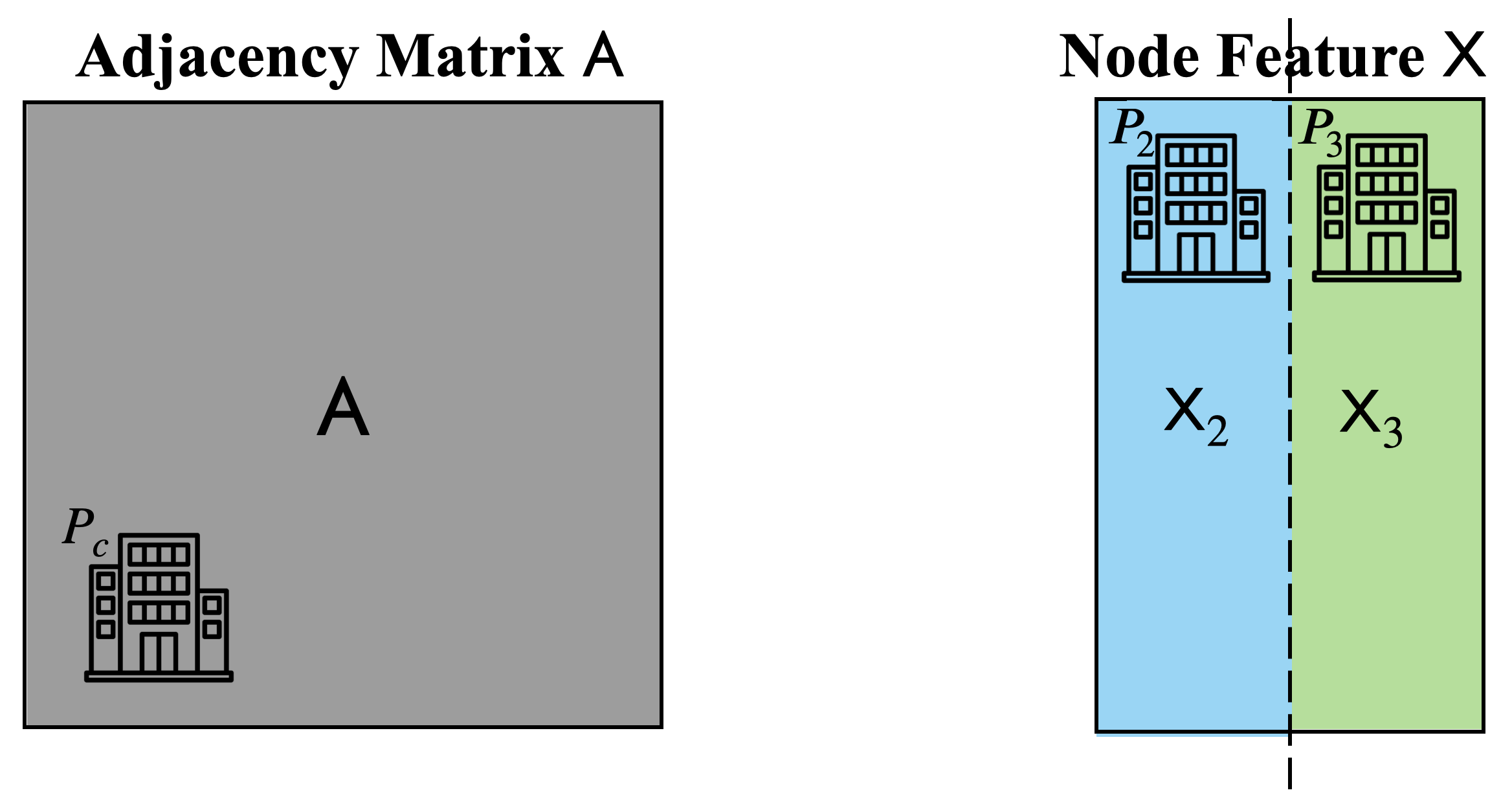}
		\label{fig:vertical_part}
		} 
	   \caption{Illustration of data partitioning. 
       }
	   \label{fig:partition}
\end{figure}

We identify two types of data partitioning among organizations, namely horizontal partitioning and vertical partitioning, also illustrated in Figure~\ref{fig:partition}. Below we elaborate each partition setting.

\myparagraph{Horizontal partitioning.}
Each organization $\pp_i$ retains a local interaction graph $\Asf_{ii}$ and node features $\Xsf_i$. An independent operator $\pp_C$ observes interactions crossing organizational boundaries $\Asf_{ij}$, $i\ne j$. This setup models intermediary-observed interactions, such as a cloud firewall that records communication crossing organizational boundaries~\cite{panw-firewall}, and a payment-network
operator observes payment messages sent between participating banks~\cite{fednow}. 

\myparagraph{Vertical partitioning.}
The independent operator $\pp_C$ owns the graph
topology $\Asf$, while each $\pp_i$ holds complementary feature columns $\Xsf_i\in\mathbb{R}^{N\times d_i}$ and $\Xsf=[\Xsf_1\mid\cdots\mid\Xsf_m]$. This models settings in which one organization observes relations while other organizations contribute complementary attributes. For example, a bank $\pp_C$ owns a transaction graph, while credit-information provider $\pp_1$  holds identity-risk attributes of each account.

\myparagraph{Problem formulation.} 
Here we formalize the problem of privacy-preserving GAD under cross-silo partitioning.  We assume there are $n+1$ online parties $\pp_C, \{\pp_1,\pp_2,\ldots,\pp_n\}$ who want to jointly train/run GAD models without revealing their own data. In the training stage, each party $i$ contributes its training data with secret sharing and obtains a global GAD model after training is complete. In the testing stage, each party $i$ contributes its testing data with secret sharing and applies the learnt GAD model to classify a node $v \in \mathcal{V}_i$ or an edge $e \in \mathcal{E}_i$ into either normal or anomalous. There is also a preprocessing
randomness generator $P_R$ to distribute correlated randomness for the $n+1$ parties.

\myparagraph{Requirements and design choices.}
The design follows three cross-silo GAD requirements: (i) edges themselves are sensitive in fraud and intrusion detection, motivating cross-silo topology protection; (ii) participating organizations observe internal communications while $\pp_C$ holds inter-organization connections, motivating the asymmetric ownership model and DecomAssem; and (iii) anomalous patterns are often visible over time, motivating private GRU, edge selection, and decoding. 

Although GAD can be regarded as a binary classification problem, it introduces a unique challenge of data imbalance~\cite{tang2022rethinking}, as the abnormal instances are usually much less than the normal instances. Hence, it is crucial that the trained GAD model achieves \textit{high precision} on the testing data.

\myparagraph{Threat model.}
\label{subsec:threat}
Under horizontal partitioning, $\pp_i$ knows $\adjmat_{ii}$ and rows in $\Xsf_i$, and $\pp_C$ knows $\adjmat_{ij}$ for $i\neq j$. Under vertical partitioning, $\pp_i$ knows columns in $\Xsf_i$ and $\pp_C$ knows $\adjmat$. 
In the supervised learning setting, $\pp_i$ also knows the labeled malicious nodes $\mathcal{V}_i^* \subset \mathcal{V}_i$ or edges $\mathcal{E}_i^* \subset \mathcal{E}_i$.
The entities are \textit{mutually untrusted} and they are not allowed to share local data with anyone else.

We consider a \emph{semi-honest} adversary, where the adversary honestly follows the protocols but is curious to infer information about other parties' data from the communication. 
For both partitioning settings, the adversary may corrupt any subset of up to $n-1$ parties from $\{\pp_1,\ldots,\pp_n\}$, or it may corrupt $\pp_C$. However, the adversary does not simultaneously corrupt $P_C$ and a $\pp_i \in \{\pp_1,\ldots,\pp_n\}$. We also assume  $P_R$ does not collude with an online party to reconstruct the correlated randomness it distributes.
These assumptions are necessary because EAGLE executes several protected
two-party computations between $P_C$ and individual parties before
converting their outputs into $n$-party shares.
Public metadata include tensor and partition sizes, block edge counts, and selection lengths.
Compared to CoGNN~\cite{ccs/ZouLSLXX24} and
RingSG~\cite{cryptoeprint:2025/1209}, \system keeps cross party topology hidden under the above non-collusion assumptions, as they assume that each
cross-party adjacency block $\adjmat_{ij}$ is known to both $\pp_i$ and $\pp_j$. 



Some variations of our threat model have been considered. In Section~\ref{subsec:protocols}, we formalize the leakage when $\pp_C$ colludes with $\pp_i$. The protocols can be lifted to malicious security instead of semi-honest security by requiring actively
secure instantiations, like authenticated secret sharing~\cite{abspoel2021efficient} and actively secure oblivious transfer (OT) extension~\cite{keller2015actively} with sender- and receiver-consistency checks.




 

\section{Framework}\label{sec:framework}


\subsection{\system's Architecture}

\begin{figure}[t]
    \centering
    \includegraphics[width=1.0\linewidth]{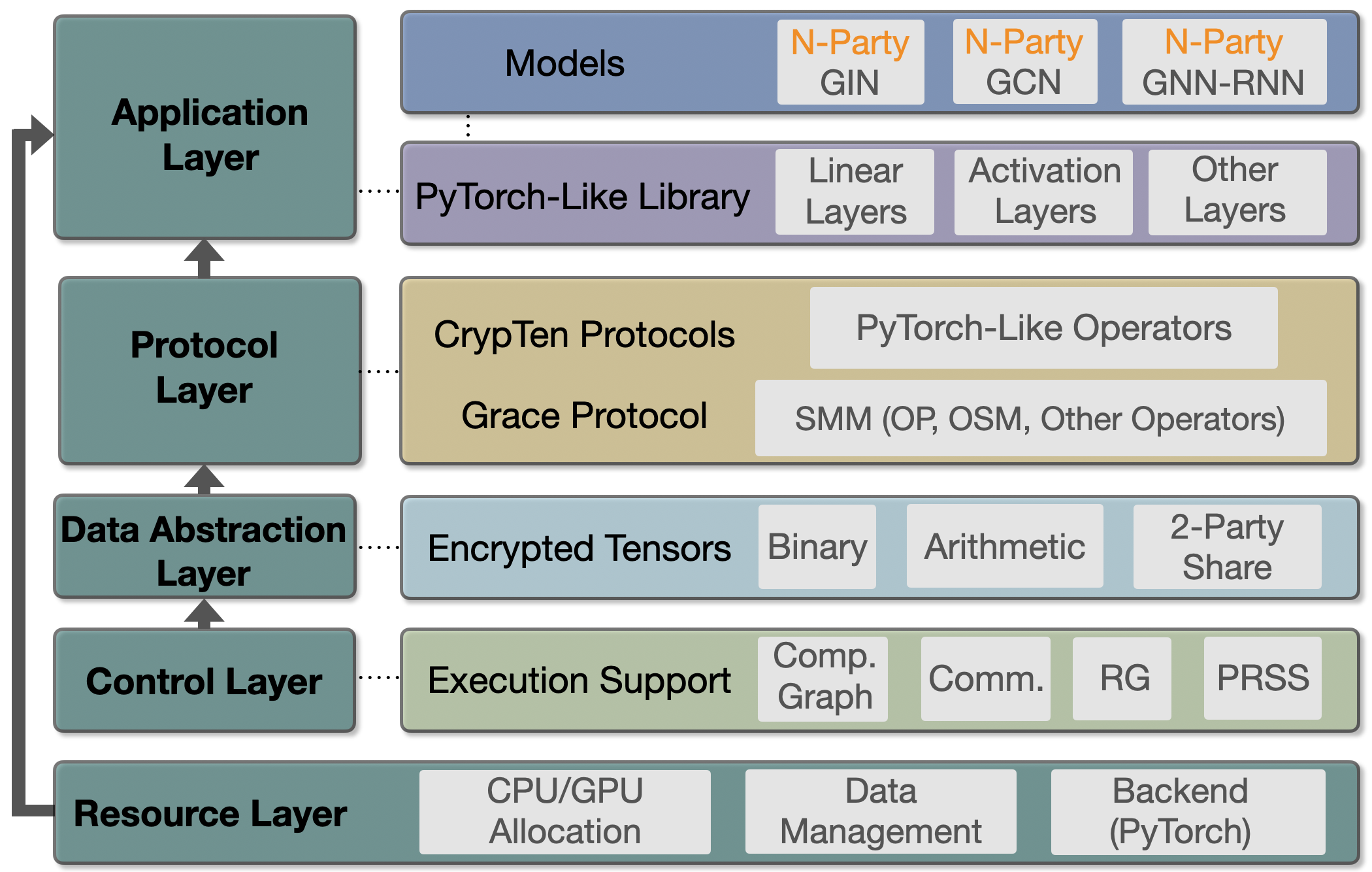}
    \caption{EAGLE Architecture.
    }
    \label{fig:architecture}
\end{figure}

Figure~\ref{fig:architecture} presents \system as a multi-layered framework for integrating secure computation and graph-based anomaly detection (GAD). The \emph{Application Layer (AL)} provides standard model components including GCN, GIN, and GCN--RNN that are widely used by GAD applications. The \emph{Protocol Layer (PL)} hosts CrypTen operations, the sparse graph protocols, and private model operators. The \emph{Data Abstraction Layer (DAL)} represents binary, arithmetic, two-party, $n$-party, and private sparse tensors. The \emph{Control Layer (CL)} manages the computation graph, communication, randomness, and execution paths, while the \emph{Resource Layer (RL)} maps them to CPU/GPU resources and the PyTorch backend. 

 
The design of \system architecture is  modularized, separating application logic, secure protocol execution, data confidentiality, system control, and resource management. This decoupling not only enhances maintainability and extensibility but also allows ongoing advances in cryptographic protocols, GNNs, and hardware backends to be integrated seamlessly. The multi-layered framework provides \textit{end-to-end} support for developers to build MPC-backed GAD applications,
a goal that cannot be achieved by prior works.


\subsection{PyTorch-like Interfaces for AL}\label{subsec:interface}

\system provides an easy-to-use, PyTorch-style interface for private graph
computation by integrating a private sparse tensor into 
\texttt{crypten.cryptensor}.
\system overrides the matrix multiplication operator \texttt{@} in PyTorch, so application code uses the familiar \texttt{A @ X} expression 
regardless whether the feature operand is plaintext or
secret-shared. 
The interface automatically dispatches the operation to local
products, $\Pi_{\mathrm{SMM}}$ for sparse matrix multiplication, and the required share conversions. The tensor records the protected sparse decomposition and
block-placement metadata, and the fixed adjacency is decomposed once during
initialization and reused across layers, batches, and epochs. 
A code example is shown in Appendix~\ref{app:interface}.

\subsection{Decomposition and Partitioning in DAL}\label{subsec:decom}


Graph aggregation is the dominant bottleneck in GAD applications that handle large global graphs. A generic MPC framework treats both the adjacency matrix
\texttt{A} and the feature columns \texttt{X} as globally secret-shared
tensors and evaluates $\aggfun(\Xsf,\Asf)$  as one monolithic secure
operation. 
This approach ignores two properties of cross-silo GAD
workloads. First, transaction, communication, and interaction graphs
are highly sparse.
Second, the inputs are not initially
secret-shared among all parties: each organization already holds part
of the graph or feature columns in plaintext. Secret-sharing these
local inputs globally before every graph operation therefore discards
useful ownership information and introduces unnecessary computation
and communication.

\system addresses this inefficiency with a two-phase decompose and assemble (\texttt{DecomAssem}) matrix operation and the designs for both partition modes are described below. 

\myparagraph{Horizontal partitioning.}
Under this setting, $\pp_i$ knows the sub-matrix $\adjmat_{ii}$ of the adjacency matrix and $\Xsf_i \in \Rbb^{|\vertex_i|\times d}$ of the node features. $\adjmat_{ij}$ for $i\neq j$ is known by the $\pp_C$. Through basic linear algebra, $\Hsf = \adjmat\cdot \Xsf$ can be computed as: 
\begin{equation}\label{eq:block-propagation}
\begin{aligned}
\begin{bmatrix}\Hsf_1\\ \vdots\\ \Hsf_m\end{bmatrix}
&=
\begin{bmatrix}
\Asf_{11}&\cdots&\Asf_{1m}\\
\vdots&\ddots&\vdots\\
\Asf_{m1}&\cdots&\Asf_{mm}
\end{bmatrix}
\begin{bmatrix}\Xsf_1\\ \vdots\\ \Xsf_m\end{bmatrix},\\
\Hsf_i&=\Asf_{ii}\Xsf_i+\sum_{j\ne i}\Asf_{ij}\Xsf_j .
\end{aligned}
\end{equation}
where $\Hsf_i = \sum_{j=1}^n \adjmat_{ij}\cdot \Xsf_j = \adjmat_{ii}\cdot \Xsf_i + \sum_{j\neq i} \adjmat_{ij}\cdot \Xsf_j$. 
With this decomposition, $\adjmat_{ii}\cdot X_i$ can be computed locally by $P_i$ on plaintext in the first layer. In later layers $X_i$ is secret-shared and $\Pi_{\mathrm{SMM}}$ is required for this operation. 
Each $\adjmat_{ij}\cdot \Xsf_j$ for $i\neq j\in[n]$ can be computed using a two-party computation protocol between $\pp_C$ and $\pp_j$ where $\pp_C$ knows $\adjmat_{ij}$ and $\pp_j$ knows $\Xsf_j$.  Thus a large multiparty sparse multiplication is decomposed into local products and smaller pairwise sparse products.

\myparagraph{Vertical partitioning.} 
In the simple case where $\adjmat$ is fully known by $\cc$, and $\Xsf = \begin{bmatrix}
\Xsf_1 & \Xsf_2 & \cdots & \Xsf_n
\end{bmatrix}$ is distributed to $n$ parties, $\Hsf = \begin{bmatrix}
\adjmat\cdot \Xsf_1 & \adjmat\cdot \Xsf_2 & \cdots & \adjmat\cdot \Xsf_n
\end{bmatrix}$ and can be computed by a two-party computation protocol between $\pp_C$ and each $\pp_i$.

\myparagraph{Pairwise-to-multiparty assembly.}
$n$-PC shared tensors are converted to two party shared format before $\Pi_{\mathrm{SMM}}$. All owners except $\pp_j$ send their shares of a hidden block $\langle X_j\rangle^n$ to $\pp_C$, which sums them. We denote it by $\Pi_{\mathrm{Conv}}^{n\to2}$. 
At the end of the protocols above, $\pp_C$ and each $\pp_i$ holds the 2-PC shares, which cannot directly be applied to execute the remaining computations over $n$-PC shares. 
\system therefore introduces a lightweight share-conversion step.
Suppose $\pp_C$ and $\pp_i$ hold two-party shares
$x_C+x_i=x$. Every other party generates a pseudo-random share, which can be efficiently realized with pre-shared seeds produced by the Randomness Generator (RG), with
the shares of the non-participating parties summing to zero. 
We denote this protocol as $\langle a \rangle^n\gets \Pi_\text{Conv}(\langle a \rangle)$.


The conversion serves as the assembly phase of \texttt{DecomAssem}. After
each pair $(\pp_C,\pp_i)$ computes its sparse
contribution, \system converts the outputs to the common sharing domain
and adds them to reconstruct the secret-shared global graph
propagation result. 
For the integration with our application layer, we add an extra type of encrypted tensor which is designed for sharing arithmetic tensors between 2 parties. This tensor type is only used in $\Pi_{\mathrm{SMM}}$ protocol.


\subsection{Private Graph and Temporal Operators in PL}
\label{subsec:protocols}

Section~\ref{subsec:decom} transforms cross-silo graph
propagation into local products and pairwise sparse products. Next, we
describe how \system securely realizes these products, assembles them
into an $n$-party GNN computation, and supports the nonlinear
operators needed by static and temporal GAD models.

For GNN graph aggregation operator $\aggfun(\Xsf,\Asf)$, a generic MPC framework like CrypTen represents $\Asf$ as a dense secret-shared tensor and invokes secure dense matrix multiplication, with its computation and communication overhead scale with $|\mathcal{V}|^2$. High overhead is also observed in other systems like CoGNN, as surveyed in Section~\ref{subsec:related}. As GAD dataset is often very sparse (i.e.,  $|\mathcal{E}| \ll |\mathcal{V}|^2$), we adopted and customized the two-party sparse matrix multiplication protocol $\Pi_{\mathsf{SMM}}$ from Grace~\cite{zheng2025virgos}, which also provides full-graph protection (see Section~\ref{subsec:related}) necessary for GAD applications in which cross-organizational interactions are sensitive. 

At a high level, $\Pi_{\mathsf{SMM}}$ first represents the sparse graph as two bipartite routing stages. Then it combines a graph decomposition with oblivious permutation $\Pi_{\mathrm{OP}}$ and oblivious selection-multiplication $\Pi_{\mathrm{OSM}}$. These primitives perform message propagation only along the $|\mathcal{E}|$ encoded edges. We review Grace's decomposition and the two subprotocols in Appendix~\ref{app:execution-details}.

\myparagraph{From two-party SMM to multi-silo GNN execution.}
We generalize all sub-protocols of Grace efficiently from 2-PC to $n$-PC for the aforementioned partitioning settings. During computation, $\pp_C$ decomposes the cross-organization blocks, each pair $(\pp_C,\pp_j)$ runs $\Pi_{\mathrm{SMM}}$, and $\Pi_{\mathrm{Conv}}$ returns the pairwise result to the common $n$-party representation. 

\begin{algorithm}[t]
\caption{Multi-party Private GCN Inference.
}\label{alg:gcn}

$\pp_i$ holds $A_{ii}, X_i$ for $i\in[n]$ and $\pp_C$ holds $A_{ij}$ for all $i\neq j \in[n]$. \\
\begin{algorithmic}[1]
\For{$j\in[n]$}
\State $\pp_C$ sets $\bar A_j=\mathrm{Concat}(A_{ij})_{i\ne j}$ \label{alg:gcn:decomp}
\EndFor
\For{$l=0,\ldots,\mathbb{L}-1$} \Comment{GCN layers}
\For{$j\in[n]$}
\If{{$l=0$ and $X_j$ is local to $\pp_j$}} \label{alg:gcn:input-check}
\State {$\pp_j$: $H_{jj,l}\gets A_{jj}X_j$} \Comment{plaintext} \label{alg:gcn:local-diag}
\State {$\pp_j$: $\langle H_{jj}\rangle_l^n\gets\mathrm{Share}^n(H_{jj,l})$} \label{alg:gcn:local-share}
\State {$\pp_C,\pp_j$: $\langle\bar H_j\rangle_l\gets\Pi_{\mathrm{SMM}}(\bar A_j,X_j)$} \label{alg:gcn:cross-local}
\Else
\If{{$l=0$}}
\State {Parties initialize $\langle X_j\rangle_0^n$ from local features.} \label{alg:gcn:init-shared}
\EndIf
\State {Parties run $\langle X_j\rangle_l\gets\Pi_{\mathrm{Conv}}^{n\to2}(\langle X_j\rangle_l^n)$} \label{alg:gcn:n-to-two}
\State $\pp_C,\pp_j$: $\langle\bar H_j\rangle_l\gets\Pi_{\mathrm{SMM}}(\bar A_j,\langle X_j\rangle_l)$ \label{alg:gcn:cross-smm}
\State {$\pp_j,\pp_C$: $\langle H_{jj}\rangle_l\gets\Pi_{\mathrm{SMM}}(A_{jj},\langle X_j\rangle_l)$} \label{alg:gcn:private-diag}
\State {$\pp_C$ coordinates $\langle H_{jj}\rangle_l^n\gets\Pi_\mathrm{Conv}(\langle H_{jj}\rangle_l)$} \label{alg:gcn:diag-to-n}
\EndIf
\State {$\pp_C$ coordinates $\langle\bar H_j\rangle_l^n\gets\Pi_\mathrm{Conv}(\langle\bar H_j\rangle_l)$} \label{alg:gcn:two-to-n}
\State {$\pp_1,\ldots,\pp_n$: insert $\langle H_{jj}\rangle_l^n$ at block $j$ of $\langle\bar H_j\rangle_l^n$ to get $\langle H_j\rangle_l^n$}\label{alg:gcn:integrate}
\EndFor
\State $\pp_1,\ldots,\pp_n$: $\langle H\rangle_l^n\gets\sum_j\langle H_j\rangle_l^n$
\State $\pp_1,\ldots,\pp_n$: $\langle Z\rangle_l^n\gets\Pi_\mathrm{Mult}(\langle H\rangle_l^n,\langle W_l\rangle^n)$ \label{alg:gcn:mult}
\If{$l<\mathbb{L}-1$}
\State $\pp_1,\ldots,\pp_n$: $\langle X\rangle_{l+1}^n\gets\Pi_\mathrm{ReLU}(\langle Z\rangle_l^n)$ \label{alg:gcn:relu}
\EndIf
\EndFor
\State\Return {$\langle Z\rangle_{\mathbb{L}-1}^n$} \label{alg:gcn:return}
\end{algorithmic}
\end{algorithm}

Algorithm~\ref{alg:gcn} presents our private Graph Convolutional Network (GCN) inference protocol for the horizontal partitioning setting.
In the preprocessing phase, parties decompose their adjacency matrices and {prepare local or secret-shared feature data} to start the MPC protocol. The GCN propagation then proceeds step by step for each graph convolution. {Shared inputs are converted to two-party shares} in Line~\ref{alg:gcn:n-to-two}. In Lines~\ref{alg:gcn:cross-local} and~\ref{alg:gcn:cross-smm}, $\pp_C$ and each $\pp_j$ compute sparse matrix multiplications for adjacency propagation ($\Pi_\mathrm{SMM}$), with {$A_{jj}X_j$} computed locally on $\pp_j$ {for local first-layer inputs and using $\Pi_\mathrm{SMM}$ for shared inputs} (Line~\ref{alg:gcn:private-diag}). The results are {converted to $n$-party shares and aggregated} to continue the secure matrix multiplication with the model weights ($W_l$) using a protocol $\Pi_\mathrm{Mult}$ in Line~\ref{alg:gcn:mult}. Non-linear activations are securely computed: if it is the final layer, a softmax output protocol ($\Pi_\mathrm{Softmax}$) is used. Otherwise, ReLU is applied. 

Algorithm~\ref{alg:gcn} can be easily customized to the vertical partitioning setting. 
$\pp_C$ preprocesses the full adjacency matrix $A$ once and skips the construction of $\bar A_j$ in Line~\ref{alg:gcn:decomp}. The parties first concatenate their secret-shared feature blocks column-wise to form $X_0$. At each layer $l$, they apply $\Pi_{\mathrm{SMM}}$ to $A$ and the full input matrix $X_l$ and convert the resulting shares of $AX_l$ to $n$-party shares. The remaining steps Line~\ref{alg:gcn:mult} onward are the same as in horizontal partitioning and we omit the full description of the protocol. 

\myparagraph{Private GNN-RNN and GRU.} 
Previous works like CoGNN all represent the ingested data as a single \textit{static} graph $\mathcal{G} = \{\mathcal{V}, \Asf, \Xsf\}$, with the edges and nodes summarizing the data collected from the entire training or testing phases. However, static graph can miss attacks or fraud patterns that are visible only through their temporal ordering~\cite{ekle2024anomaly}. 
\system supports \textit{Discrete Temporal Graph (DTG)}, which produces one snapshot graph for one time period (e.g., an hour) continuously. 
A GNN first encodes each snapshot, and a RNN encoder captures dependencies across the resulting sequence. The costs therefore grow with snapshot count. Setup is amortized across
epochs. 
More formally, the GNN-RNN architecture can be written as:
\begin{equation}\label{eq:encoder}
    [Z_1, \dots, Z_T] = \text{RNN}([\text{GNN}(\mathcal{G}_1), \dots,  \text{GNN}(\mathcal{G}_T)])
\end{equation}
where $\mathcal{G}_i$ represents the snapshot at the period $i$ ($1 \leq i \leq T$), $Z_i$ represents the node embeddings updated by RNN. 

We consider the embeddings generated by the GNN encoder also private, so \system includes a MPC-version of RNN that \textit{directly} computes on the secret shares of embeddings. Though prior works like SiRnn~\cite{rathee2021sirnn} supports secure RNN inference, they are incompatible with the CrypTen framework, so we implement a new RNN operator, following the more recent Gated Recurrent Unit (GRU)~\cite{8053243} design. The GRU module is implemented primarily with $\Pi_{\mathrm{Mult}}$, $\Pi_{\mathrm{Sigmoid}}$ and $\Pi_{\mathrm{Tanh}}$. It accepts encrypted snapshots coming from different parties and aligns them by their designated time periods before computation.
With this module, \system supports the GNN-RNN model.

\myparagraph{Low-round private sigmoid.}
For the sigmoid function used by GRU, the existing implementations are inefficient. 
CrypTen evaluates $\sigma(x)=1/(1+e^{-x})$ by approximating the exponential through repeated squaring and the reciprocal through Newton--Raphson iterations. Although accurate, these two iterative procedures contain sequential secure multiplications and therefore incur high round complexity,
especially when repeated throughout a GRU.

 \system instead uses a precomputed degree-$9$ Chebyshev polynomial on $[L,R]=[-4.65,5.0]$. Its public coefficients are multiplied locally, and the polynomial is evaluated with the Clenshaw recurrence without materializing all Chebyshev basis terms. Inputs outside the interval are saturated to $0$ or $1$, and the two range checks are stacked into one sign-test invocation. The complete protocol is presented in Algorithm~\ref{alg:chebyshev-sigmoid} of Appendix~\ref{app:sigmoid}, together with additional details.
\subsection{Resource Management and Optimization}
\label{subsec:resource}

The protocol layer described above determines Eagle's secure execution
semantics, while the resource layer optimizes its implementation on
modern CPU/GPU platforms. Our implementation focuses on two bottlenecks described below.

\myparagraph{GPU-native communication.} 
Graph propagation in \system consists of multiple pairwise secure
computations executed between different participants. 
CrypTen relies on the \texttt{Gloo} backend~\cite{pytorch-gloo} for point-to-point communication, whose GPU support is limited (no point-to-point \texttt{send} and \texttt{receive} operations). 
\system constructs dedicated
communication groups for every participating pair and performs direct
GPU communication whenever possible. 
During initialization, \system creates a communication group for each required pair and subsequently transfers tensor payloads using GPU-native \texttt{broadcast}. When the tensor shape is not known in advance, the sender first communicates only the shape using \texttt{send\_obj} and then broadcasts the tensor directly on GPU. Section~\ref{sec:experiments} reports the resulting CPU/GPU measurements.

\myparagraph{Cached sparse graph representation.} 
Sparse graph decomposition is reused throughout training.
During forward propagation, \system repeatedly invokes the decomposed
adjacency matrices introduced by \texttt{DecomAssem}. During backpropagation, feature gradients require the corresponding transpose.
Because the graph topology remains fixed throughout training, \system
constructs both sparse representations once during initialization and
reuses them across all epochs. This optimization eliminates repeated
sparse preprocessing while reducing memory allocation overhead.




\subsection{GAD Workflows}
\label{subsec:downstream}

The protocol layer is independent of any specific GNN architecture.
Building upon the operators described in Section~\ref{subsec:protocols},
Eagle supports both static and temporal graph anomaly detection tasks
without revealing graph topology, node features, intermediate
representations, or model parameters.

\myparagraph{Static and Temporal GAD.}
For static graphs, \system directly supports \textit{Graph Convolutional Networks (GCN)} \cite{kipf2017semi}.
Though GCN has achieved satisfactory accuracy for GAD~\cite{tang2023gadbench}, its standard form only supports transductive learning. Hence, we add support for inductive learning models such as \textit{Graph Isomorphism Networks (GIN)}~\cite{xu2018how}, to enable the detection of abnormal activities from nodes unseen in the training phase. GIN employs a sum-based aggregation with a learnable scaling factor to capture the structural differences between graphs. We implemented a GIN operator using $\Pi_{\mathrm{SMM}}$ as the aggregation function, followed by an MLP module. This operator can be combined with other neural network modules.

When the time information is available from the GAD dataset, \system builds a sequence of graph snapshots. Each snapshot is first encoded by a private GNN to obtain node embeddings, which are subsequently processed by the private GRU coupled with the low-round private sigmoid operator introduced in Section~\ref{subsec:protocols}.

\myparagraph{Node and edge classification.}
With the node embeddings produced by the GNN or RNN encoders, the abnormal nodes can be classified by 1) decoding the  embedding matrix; and 2) computing the anomaly score of each node; 3) comparing the scores to a threshold. The basic inner-product decoder can be written as: 
\begin{equation}\label{eq:decoder}
    \text{DEC}(Z) = \Pr(A=1 | Z) = \sigma(Z Z^{\intercal})
\end{equation}
For edge classification, the decoder selects $Z_s=Z[\texttt{src}]$ and
$Z_d=Z[\texttt{dst}]$ for the source and destination nodes. Since $Z$ is
secret-shared while the indices are supplied by one party, \system expresses
the selection as dense multiplication:
$Z_s=\Pi_{\mathrm{Mult}}(S_{\mathrm{src}},Z)$ and
$Z_d=\Pi_{\mathrm{Mult}}(S_{\mathrm{dst}},Z)$, where the selection tensors are
encrypted. This protects the selected edge identities while leaking the number
of edges in each subgraph.

\myparagraph{Training and optimizers.} 
\system supports both inference and end-to-end training. During
backpropagation, the adjacency matrix is treated as fixed, so no
gradient is computed for it; only the gradient with respect to the
feature operand is propagated through each
$\Pi_{\mathsf{SMM}}$ invocation. The transposed sparse decomposition
needed for this gradient is cached as described in
Section~\ref{subsec:resource}. 
For the evaluated temporal edge model, it samples an equal number of non-existent edges and observed edges and sends both classes through the same protected decoder and loss. 

\system support both SGD and Adam optimizers. For Adam, we use the inverse square root sub-protocol in~\cite{popets/AttrapadungHIKM22}. It is evaluated using a frexp-style mantissa extraction, converting the input $x$ into the form $\bar x \cdot 2^c$, where $\bar x \in \left[\frac{1}{2}, 1\right)$, followed by 2 Newton-Raphson iterations. While this method is originally defined over the finite field $\Zbb_p$, we adapt and implement it over the ring $\Zbb_{2^n}$. The complete training protocol
and optimizer details appear in Appendix~\ref{app:training}.

\subsection{Security Analysis}
\label{subsec:proof}

As mentioned earlier, we assume that $\pp_C$ does not collude with any $\pp_j$, as otherwise they can reconstruct the 2-PC shares of the intermediate results of $\langle X_j\rangle_l$ (Line 9 of Algorithm~\ref{alg:gcn}) starting from the second layer. 
Under this assumption, our scheme ensures full security against semi-honest adversaries. The ideal functionality and a proof sketch are presented in Appendix~\ref{sec:security_analysis}.

If $\pp_C$ colludes with $\pp_j$ ,
we formalize the leakage as: 
\[
\mathcal{L}_{j,u,l} =  \mathrm{ReLU}(\sum\nolimits_{v\in\mathcal{N}(u)}X_{v,(l-1)}\cdot W_{l-1}), 
\]
for every node $u$ in the subgraph of $\adjmat_{jj}$, $l=1,2,\ldots,\mathbb{L}-1$, where $\mathcal{N}(u)$ denotes the set of neighbors of $u$ in $\adjmat$. That is, the adversary learns the aggregated information about the neighbors of each node known by $\pp_j$ after the activation function. 

In either collusion patterns, the security guarantee is stronger than CoGNN~\cite{ccs/ZouLSLXX24} and RingSG~\cite{cryptoeprint:2025/1209}, as they assume $\adjmat_{i,j}$ is publicly known by both $\pp_i$ and $\pp_j$ for all $i\neq j$.

\section{Experiments}
\label{sec:experiments}


We evaluate \system on both static and temporal GAD
tasks to answer the following questions.

\textbf{RQ1.} How efficient is \system for privacy-preserving GAD?

\textbf{RQ2.} How well does \system scale with increasing numbers of
participants and different partitioning settings?

\textbf{RQ3.} How much utility does \system preserve compared with
plaintext training?

\textbf{RQ4.} How much do \system's proposed optimizations improve
end-to-end performance?

Unless otherwise specified, experiments are conducted under the LAN
setting (4 Gbps bandwidth and 1 ms latency). WAN (200Mbps, 10ms latency) results are reported
in Appendix~G.

\subsection{Experimental Setup}
\label{subsec:setup}

\myparagraph{Environment.}
We evaluate \system’s GPU performance on 11 AWS g6.xlarge instances, each comes with a NVIDIA L4 GPU. For CPU only experiments, we use 11 AWS m5a.2xlarge instances, each has 8 cores of AMD EPYC 7000 series processors and 32 GB of memory. The operating system on both machine is Ubuntu 22.04.5 LTS.

\myparagraph{GAD models.} 
We evaluate both static and temporal GAD models.
For node anomaly detection we consider GCN and GIN.
Both models contain two graph convolution layers with hidden dimension
64 and dropout rate 0.5.
For temporal edge anomaly detection we evaluate a GCN--GRU model.
The GCN encoder uses hidden dimension 32, followed by a GRU with hidden
dimension 32 and output dimension 16.
Unless otherwise specified, all MPC computations use 16-bit fixed-point
representations.

\myparagraph{Datasets.} The node classification was evaluated on Weibo \cite{10.1145/3340531.3411979}, Reddit \cite{10.1145/3292500.3330895}, Tolokers \cite{platonov2023critical} and Elliptic \cite{graph.aml.gcn} datasets.
 We evaluated edge classification models on the Enron10 \cite{10.1002/wics.1217}, COLAB \cite{10.1007/978-3-319-46128-1_25} and Facebook \cite{10.1145/1592665.1592675} datasets. 
 These datasets cover practical graph scales, ranging from 8K to 200K nodes and from 168K to 500K edges.
 The dataset statistics are shown in Appendix~\ref{app:dataset}.
 
 \myparagraph{{Splits and labels.}}
{
Node evaluation uses the supplied training, validation, and test masks: 40/20/40 for Reddit and Weibo, 50/25/25 for Tolokers, and the supplied temporal split for Elliptic. Temporal models train on earlier snapshots and test on the last three. To predict edges at $t+1$, the encoder receives only graphs through $t$, excluding the target snapshot. Observed edges provide positive labels and the non-existed edges sampled at equal amount provide negative labels.} 

\myparagraph{Metrics.}
We report area under the receiver-operating-characteristic curve (AUC) for node GAD and AUC and average precision (AP) for temporal edge GAD. Runtime and communication are measured per training epoch or inference pass as wall-clock seconds and total computation traffic. Timings exclude one-time graph decomposition and cached-representation initialization but include all model operations, inter-party communication, and correlated-randomness delivery. The reported training and inference timings include share conversion and the secure sparse products. 

\subsection{Efficiency and Scalability}\label{subsec:exp_comm}

We first evaluate whether Eagle provides practical performance for
privacy-preserving GAD.
Experiments vary the number of participating organizations from two to
ten under both horizontal and vertical partitioning. In each horizontal split, nodes are divided evenly among the $n$ owners, who retain the features and internal edges of their assigned nodes. $\pp_C$ holds the cross-owner edges. In each vertical split, the owners divide the feature columns evenly and $\pp_C$ holds the graph. 
While edge classification was tested on both GPU and CPU, node classification tasks were evaluated only on CPU, as the number of parties increases, the larger graphs required for node classification exceed the memory capacity of a single GPU in our environment. 


\begin{figure*}[h]
\centering
\subfloat[GCN Horizontal partitioning]{
		\includegraphics[width = 4.2cm]{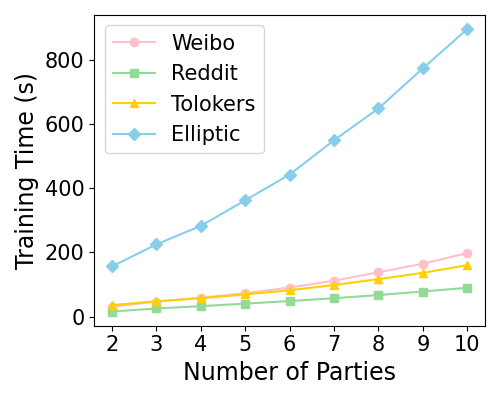}
		\label{fig:H_gcn_times}
		}
\subfloat[GCN Vertical partitioning]{
		\includegraphics[width = 4.2cm]{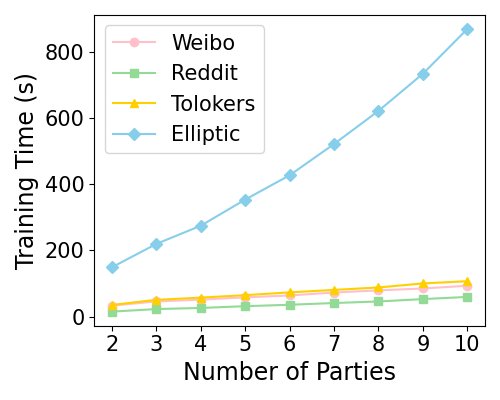}
		\label{fig:V_gcn_times}
		}
\subfloat[GIN Horizontal partitioning]{
		\includegraphics[width = 4.2cm]{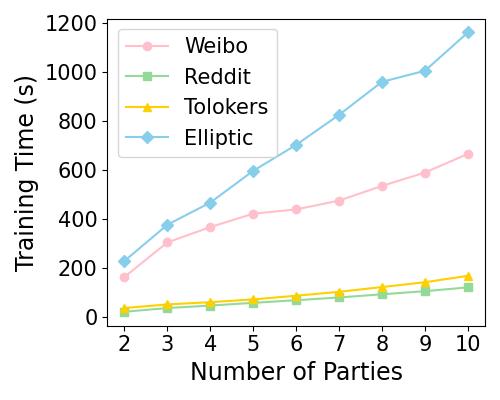}
		\label{fig:H_gin_times}
		}
\subfloat[GIN Vertical partitioning]{
		\includegraphics[width = 4.2cm]{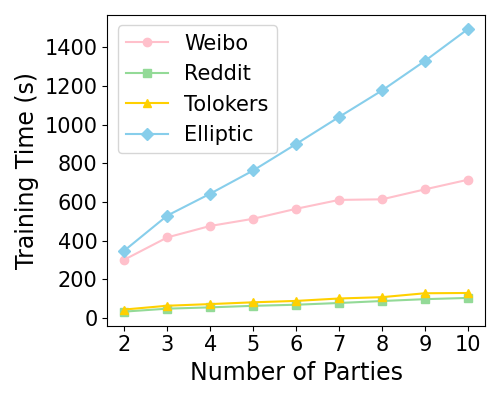}
		\label{fig:V_gin_times}
 		} 
\caption{Per Epoch Training Time of Node Classification Models on CPU}
        \label{fig:gad_time}
\end{figure*}





\myparagraph{Runtime.} 
Figure~\ref{fig:gad_time} reports the per-epoch training time.
Across all evaluated workloads, runtime increases approximately
linearly with the number of participating organizations.
For example, horizontally partitioned GCN training on the Elliptic
dataset increases from 2 to 10 parties by only 5.7$\times$,
requiring 895.8 seconds per epoch for the largest configuration.
GIN exhibits similar scaling behavior although it is consistently slower
than GCN because of its more expensive aggregation function.
Horizontal partitioning achieves slightly lower runtime (i.e., 1,161.2 seconds per epoch for the largest configuration on Elliptic) because each
feature block interacts only with the central graph owner rather than
requiring multiple cross-partition sparse propagations.

Overall, these results demonstrate that Eagle scales well as additional
organizations participate in collaborative graph learning. In Appendix~\ref{app:inference}, we report the private-inference runtime.


\myparagraph{Communication.} 
We measure the communication costs for each model and partitioning type using the SGD optimizer. 
For GCN, the communication cost for two-party training ranges from 1.3 to 8.9~GB under vertical partitioning and from 1.3 to 9.5~GB under horizontal partitioning. The horizontally partitioned Elliptic dataset requires the most communication among the four datasets, costing 159.8~GB with ten parties; the corresponding cost under vertical partitioning is 153.9~GB. 
The communication cost scales approximately linearly with the number of parties. GIN requires more communication because its aggregation takes place before the linear layer. For GCN--RNN, ten-party training on the vertically and horizontally partitioned Facebook dataset costs 34.5 and 37.0~GB, respectively. 
The complete communication costs of private training and inference are reported in the extended version.

\subsection{Comparison with Prior Work}\label{subsec:compare}

\begin{figure}[h]
\subfloat[Training Communication]{
		\includegraphics[width = 4.1cm]{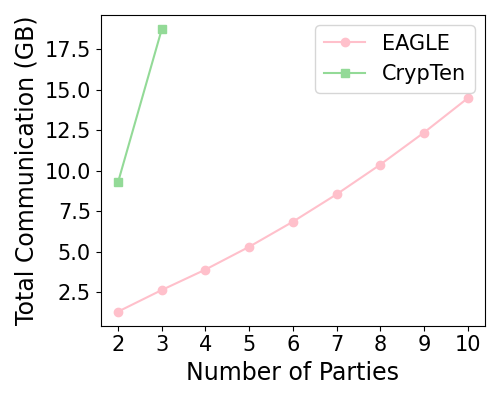}
		\label{fig:dense_V_gcn_comms}
		}
\subfloat[Training Time]{
		\includegraphics[width = 4.1cm]{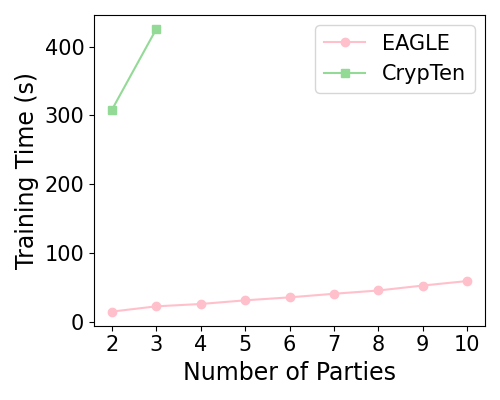}
		\label{fig:dense_V_gcn_times}
		}
\caption{Training Comparison Between \system and CrypTen}
        \label{fig:dense_gcn}
\end{figure}

\myparagraph{CrypTen.}
We compare \system with CrypTen's dense implementation by replacing
our sparse graph operators with CrypTen's dense matrix
multiplication on the Reddit dataset.
As shown in Figure~\ref{fig:dense_gcn}, \system achieves
20.5$\times$ and 18.8$\times$ lower training latency for
$n=2$ and $3$, respectively, while reducing communication
to only 13.8\%--14.0\% of the dense implementation.
Moreover, CrypTen runs out of memory beyond three parties,
whereas \system scales to ten parties.
Inference results are shown in Appendix~\ref{app:dense}.


\myparagraph{CoGNN and RingSG.} Table~\ref{tab:comparison_summary} shows that \system provides stronger privacy guarantees than CoGNN and RingSG, by
keeping cross-silo graph topology hidden from participating
organizations while supporting both horizontal and vertical
partitioning together with node- and edge-level GAD.
Although the privacy assumptions differ, we also compare their
performance on identical workloads.
Appendix~\ref{app:cognn} shows that \system achieves
1.48--4.84$\times$ lower runtime with comparable detection
accuracy (within 1.75 AUC points).
The runtime gap decreases as the number of organizations grows,
since more pairwise sparse computations and share conversions
are required.

\subsection{Utility Preservation}\label{subsec:accuracy}

Next we evaluate whether secure execution affects anomaly-detection
accuracy.
We test GAD models using vertical partitioning with two data-computation parties. The model structures are kept the same for encrypted and plaintext models, while learning rates are selected separately from a set of candidate values to account for fixed-point optimization. Table~\ref{tab:result_gad} reports the AUC of GCN and GIN for node classification. The absolute AUC difference between encrypted and plaintext SGD is at most 2.44 percentage points across the eight entries. For temporal edge GAD, the largest displayed secure-versus-plaintext gap across AUC/AP and both optimizers is 6.39 points (COLAB AUC with Adam) in Table~\ref{tab:result_euler}, while several secure results are higher. Appendix~\ref{app:variance} {reports how GCN accuracy varies across runs on citation networks}.

We also tested model training using Adam. 
Compared with SGD, Adam improves both encrypted and
plaintext models in most evaluated settings. 
For GCN--RNN, Adam provides substantial improvement over SGD, although a performance gap remains between plaintext and MPC models on Elliptic and COLAB. 

Overall, Eagle preserves the effectiveness of GAD
while providing strong confidentiality guarantees.
The remaining accuracy differences are primarily caused by fixed-point
precision and nonlinear approximation during MPC execution rather than
the graph protocols themselves.


\begin{table}[t]
\small
    \caption{Static Node Classification Results}\label{tab:result_gad}
    \centering
    \setlength\tabcolsep{5pt}
    \begin{tabular}{c|c|c|c|c|c}
    \toprule[1pt]     & \textbf{Dataset}   &  \textbf{Weibo} &  \textbf{Reddit} & \textbf{Tolokers} & \textbf{Elliptic}\\
    \cmidrule[1pt]{1-6}
  \multirow{3}{*}{GCN}    & MPC-SGD & 98.82 & 50.42 & 65.65 & 81.58\\
  & MPC-Adam & 99.32 & 60.32 & 68.49 & 81.71\\
  & Plain-SGD & 98.73 & 50.29 & 68.09 & 81.73\\
  & Plain-Adam & 98.47 & 59.13 & 69.74 & 85.97\\
  \cmidrule[1pt]{1-6}
  \multirow{3}{*}{GIN}    & MPC-SGD & 99.00 & 58.42 & 72.78 & 83.23\\
  & MPC-Adam & 99.10 & 58.10 & 72.77 & 88.21\\
  & Plain-SGD & 99.07 & 58.19 & 71.86 & 82.96\\
  & Plain-Adam & 98.11 & 59.93 & 74.74 & 88.31\\

    \bottomrule
    \end{tabular}
\end{table}

\begin{table}[t]
\small
    \caption{Temporal Edge Classification Results}\label{tab:result_euler}
    \centering
    \setlength\tabcolsep{6pt}
    \begin{tabular}{c|c|c|c|c}
    \toprule[1pt]     & \textbf{Dataset}   &  \textbf{Enron10} &  \textbf{COLAB} & \textbf{FB}\\
    \cmidrule[1pt]{1-5}
  \multirow{4}{*}{AUC}    & MPC-SGD &  90.26 & 71.96 & 85.66  \\
  & MPC-Adam &  94.72 & 75.96 & 88.37  \\
  & Plain-SGD &  91.08 & 71.66 & 81.23  \\
  & Plain-Adam &  93.05 & 82.35 & 88.05  \\
  \cmidrule[1pt]{1-5}
  \multirow{4}{*}{AP}    & MPC-SGD &  91.13 & 74.36 & 83.06  \\
  & MPC-Adam &  94.22 & 78.91 & 87.21  \\
  & Plain-SGD &  89.22 & 73.23 & 80.82  \\
  & Plain-Adam &  94.25 & 83.17 & 87.05  \\
    \bottomrule
    \end{tabular}
\end{table}

\subsection{Ablation Study}\label{subsec:ablation}



\begin{table}[t]
\small\centering
\caption{{Ablation Runtimes under Vertical Partitioning}}
\label{tab:ablation-runtime}
\setlength{\tabcolsep}{5pt}
\begin{tabular}{@{}crrrr@{}}
\toprule
& \multicolumn{2}{c}{{Sigmoid (COLAB)}} & \multicolumn{2}{c}{{GPU Comm. (Reddit)}}\\
\cmidrule(lr){2-3}\cmidrule(lr){4-5}
$n$ & Reciprocal & {Chebyshev} & Default & Optimized\\
\midrule
2 &  60.9 &  55.3 & 11.4 &  8.3\\
3 & 120.6 & 111.5 & 14.7 & 11.5\\
4 & 135.8 & 126.0 & 15.8 & 12.8\\
5 & 167.0 & 157.7 & 17.4 & 14.8\\
\bottomrule
\end{tabular}
\end{table}

We evaluate the contribution of \system's main system optimizations.

\myparagraph{Low-round sigmoid.} Table~\ref{tab:ablation-runtime} compares the Chebyshev and reciprocal implementations on COLAB dataset with vertical split. Chebyshev is faster at every $n$, reducing execution time by 5.6--9.2\% and showing that the gain persists across deployment sizes.

\myparagraph{GPU optimizations.}
Table~\ref{tab:ablation-runtime} evaluates GPU-native communication on Reddit dataset with vertical split.
Replacing CrypTen's CPU staging with direct GPU communication
reduces runtime across all party configurations, revealing a 1.18--1.37$\times$ speedup.
The improvement becomes larger as communication volume grows,
demonstrating that host-device transfers are a significant
bottleneck for pairwise sparse protocols. Tables~\ref{tab:cpugpu_training_time} in appendix shows additional results with Weibo GCN.


\myparagraph{Private Adam.} On horizontal Reddit GCN and COLAB GCN--GRU, replacing SGD with private Adam increases training time by at most 8.2\% and 8.0\%, respectively. The maximum communication increases are 0.4\% and 3.3\%, showing that the additional optimizer functionality introduces modest overhead on both workloads. The complete results are provided in the extended version. 

\section{Conclusion and Future Works}
\label{sec:discussion}

We present \system, a practical framework to support privacy-preserving graph-based anomaly detection with MPC. With partition-aware graph propagation and optimized MPC operators, \system supports both horizontal and vertical partitioning, static and temporal graph models, and end-to-end secure training and inference. Experiments demonstrate that \system scales to graphs containing hundreds of thousands of nodes while maintaining utility close to plaintext execution.

Future work includes extending \system to maliciously secure MPC, supporting emerging graph architectures such as graph transformers and specialized GAD models, and scaling collaborative graph learning to larger wide-area deployments. Beyond anomaly detection, \system could be extended to other graph learning tasks, such as graph-based retrieval, by combining its secure GNN operators with privacy-preserving similarity search.

\begin{acks}

This research is supported by NSF TIP-2453148 and TIP-2453149.
Any opinions, findings, and conclusions expressed in this material are those of the author(s) and do not necessarily reflect the views of the sponsors. 

\end{acks}

\bibliographystyle{ACM-Reference-Format}
\bibliography{reference}

\appendix 

\section{Ethical Use of Data} 

Our work uses publicly available datasets that have been widely adopted in prior research, and does not involve human subjects, sensitive information, or data collection. The work is explicitly aimed at enhancing privacy protection in collaborative learning, and we do not introduce new threats or risks. 

\section{Other Related Works}\label{app:related}




\myparagraph{Graph-based Anomaly Detection.}
Graph-based anomaly detection has become a critical tool for identifying outliers in relational data, with applications spanning cybersecurity \cite{7083539}, financial fraud detection \cite{NEURIPS2022_8f1918f7,10.1145/3340531.3411903}, and social network analysis \cite{10.1007/978-3-319-23528-8_17}. 
Recent key advancements for anomaly detection in graphs can be categorized into  node and edge classification \cite{9046288}.
GNNs have emerged as the dominant paradigm for anomaly detection due to their ability to learn expressive node and edge representations.
For node classification, Graph Convolutional Networks (GCNs) \cite{kipf2017semisupervised} and Graph Attention Networks (GATs) \cite{veličković2018graph} detect anomalies by aggregating neighborhood information, flagging nodes with irregular features or connectivity.
For example, in a financial transaction graph, a user node could be marked as anomalous if it suddenly experiences a significant increase in transaction volume compared to its historical patterns, indicating possible fraudulent activity or account compromise.
Edge classification can be realized either by link prediction-based methods \cite{kipf2016variationalgraphautoencoders} classify edges with low formation probability as anomalous, or by temporal GNNs (e.g., TGAT, EvolveGCN) \cite{Xu2020Inductive,pareja2020evolvegcn} detect anomalous edges in dynamic graphs by modeling evolving relationships.
For instance, in the context of a social network, an edge representing a friendship may be flagged as anomalous if it links two users who share none of the same interests or interactions, suggesting a potentially fraudulent connection. 
To implement a general privacy-preserving framework, we consider both edge and node classification models for anomaly detection. 

\myparagraph{MPC for Machine Learning.}
Privacy-preserving machine learning (PPML) has attracted significant attention due to the increasing use of sensitive data, such as human facial images and medical records, in neural network training. Cryptographic techniques, most notably secure Multi-Party Computation (MPC), offer robust solutions to safeguard all inputs and intermediate values from adversarial entities during collaborative computation.
Numerous cryptographic protocols and frameworks have been developed to enable efficient secure evaluation of various neural network operations, including softmax and ReLU functions~\cite{ndss/ABY15,ccs/ABY318,neurips/crypten2020,ccs/RatheeRKCGRS20,sp21/TanKTW,uss/WatsonWP22,acsac/0021ZCPTLY23}. PrivPy~\cite{li2019privpy} provides a general secret-sharing MPC framework for privacy-preserving data mining, but does not specialize in partitioned graph learning or GAD. SecureNN~\cite{popets/WaghGC19} implements secure ReLU computation within MPC, achieving $O(\numnode d'\log (\numnode d'))$ communication cost and constant round complexity.
Nonetheless, operations involving inherently unbounded continuous functions, such as $\exp(x)$ and $1/x$ in softmax ($\mathrm{Softmax}(x) = e^{x_i}/ \sum_j e^{x_j}$) and sigmoid ($\mathrm{Sigmoid}(x) = e^x/(e^x+1)$), present additional challenges in a privacy-preserving setting. Exact computation of these functions can introduce significant overhead when $x$ must remain private. Recent works~\cite{acsac/0021ZCPTLY23} address this issue through the adoption of approximations, such as the “quasi-softmax” and “local sigmoid,” which avoid directly computing intermediate values involving $e^x$ and $1/x$.

\myparagraph{Federated Graph Learning.}
An alternative direction to for privacy-preserving graph learning is Federated Learning (FL), which trains a global model like GNN by letting the clients share the local model weights with the central server~\cite{liu2022federated}. Entente~\cite{xu2026entente} tailors cross-silo FL to graph-based intrusion detection and addresses heterogeneous client graphs and poisoning attacks. Other recent works have developed FL-based GAD~\cite{kong2024federated,liu2025federated}. HiFGL~\cite{guo2024hifgl} uses secret message passing for privacy-preserving hierarchical cross-silo/cross-device federated graph learning and can support GAD, but follows federated optimization rather than secret-sharing the complete GAD computation. Though FL-based approaches are expected to be more efficient than MPC-based approaches, they fail to provide end-to-end privacy guarantees, as the exchanged model weights suffer from various attacks like membership inference attack~\cite{nasr2019comprehensive} and gradient inversion attack~\cite{wang2019beyond}. 
Though adding noises to the model weights following differential privacy (DP) could mitigate the privacy leakage to some extend, it leads to prominent utility drop of the trained model~\cite{naseri2020local}, a consequence unwanted by the data providers. 
\section{Private sparse-tensor interface}
\label{app:interface}

Listing~\ref{lst:sample} shows the Python code of invoking the private sparse tensor under \system. By overriding the matrix multiplication operator \texttt{@}, \system significantly reduces developers' efforts of implementing MPC-backed GAD models.

\begin{lstlisting}[float=h, caption={Code snippet to define and execute a GCN model.}, label={lst:sample},escapeinside={(*@}{@*)}]
import crypten, torch
crypten.init ()
class GCNLayer(crypten.nn.Module):
    def __init__(self, in_features,
        out_features):
        # Define module using CrypTen modules
        ...
    def forward(self, x, adj_t):
    # Forward as common PyTorch modules
        ...
        x = (*@{adj\_t}@*) @ x
        ...
class GCN(crypten.nn.Module):
    # Define model as common PyTorch model
    ...
x = torch.tensor((*@{[[1.0], [2.0], [3.0]]}@*))
x_enc = crypten.cryptensor(x, src=0)
A = torch.eye(3)
A_enc = crypten.cryptensor((*@{A}@*), src=(*@{1}@*),
     ptype=crypten.mpc.sparse)
model = GCN((*@{x.size(1)}@*), 16, (*@{2}@*))
model.encrypt()
pred = model(x_enc, A_enc)
pred = pred.get_plain_text()
\end{lstlisting}

\section{Sparse pairwise realization and share assembly}\label{app:execution-details}
\myparagraph{Review of 2-party protocols in Grace.}  
$\Pi_{\mathrm{SMM}}$ is built from a sparsity-aware matrix decomposition, an oblivious permutation (OP) protocol ($\Pi_{\mathrm{OP}}$) and an oblivious selection-multiplication (OSM) protocol ($\Pi_{\mathrm{OSM}}$)~\cite{zheng2025virgos}. In sparsity-aware decomposition, a permutation $\pi$  is used to preserve the edge topology, leading to an initial decomposition of $\adjmat = \adjmat_{\mathsf{out}}'\pi \adjmat_{\mathsf{in}}'$\footnote{$\adjmat$ corresponds to $\adjmat_{ij}$ known by $\cc$ above, and we drop the subscript for simplicity.}. With this decomposition, the sparse matrix multiplication can be expressed as:
$$\adjmat\cdot \Xsf= \adjmat_{\mathsf{out}}'\pi\adjmat_{\mathsf{in}}'\cdot \Xsf,$$
which can all be computed efficiently as $\adjmat_{\mathsf{out}}',\adjmat_{\mathsf{in}}'$ represent bipartite graphs now.
Then, $\adjmat_{\mathsf{out}}'$ and $\adjmat_{\mathsf{in}}'$ are decomposed into a product of matrices, including five permutation operations ($\sigma_1,\sigma_2,\ldots,\sigma_5$) and two binary diagonal matrices ($\Gamma_1,\Gamma_2$).
These permutation operations and binary diagonal matrices in together represent the original private topology of $\adjmat$, i.e., the edge relations with or without  passing message $x$ among each pair of nodes:
$$\{\Gamma_i\}_{jj}x, \ \text{for}\  j\in [1,|\mathcal{E}|].$$

Then, $\Pi_{\mathrm{OP}}$ and $\Pi_{\mathrm{OSM}}$ are proposed to protect the permutation operations and binary diagonal matrices, respectively.
$\Pi_{\mathrm{OP}}$ takes a private permutation $\sigma$ and a private vector $\Xsf$ from the two parties, respectively, and generating a secret share $\l\sigma \Xsf\r$ between them.
In \system, we adopt $\Pi_{\mathrm{OP}}$ because $\Pi_{\mathrm{OP}}$ is more efficient than  oblivious shuffle~\cite{ndss/SongYBDC23,uss/JiaSZDG22} or sorting~\cite{ccs/AsharovHIKNPTT22}, requiring only $1$ round, compared with  $\ge 2$ rounds in counterpart works~\cite{ccs/AsharovHIKNPTT22, ccs/Araki0OPRT21}.

$\Pi_{\mathrm{OSM}}$  inputs a private bit~$s\in\{0,1\}$ from a party and secret share $\l x\r$ of an arithmetic number~$x$ and generates secret share $\l sx\r$, where $s$ defines each entry of the binary diagonal matrix.
$\Pi_{\mathrm{OSM}}$ protects whether there is an effective message passing in the graph.
Specifically, if there exist an effective message passing, $s=1$ means passing the value of $x$  to the neighbor node.
For fast and efficient computation, \system integrates $\Pi_{\mathrm{OSM}}$ to replace the heavy-weight implementation on multiplexer~\cite{ccs/RatheeRKCGRS20} and binary-arithmetic multiplication~\cite{ccs/ABY318}, both of which realized the same functionality as OSM.
All aforementioned protocols and operations have been encapsulated into PyTorch-style interfaces for further handy adoption.



\myparagraph{N-party Grace with horizontal partitioning.}
Consider a horizontal partitioning use case.
As $\pp_C$ knows the inter-edges of different parties $\pp_0, \pp_1,\ldots$ as Figure~\ref{fig:partition},  $\pp_C$ can perform the graph decomposition to obtain the topology-related operations.
Following Grace's decomposition theorem, $\pp_C$ decomposes adjacency matrix $\adjmat$ of $\mathcal{G}$ into two bipartite graphs, and then re-decompose these bipartite graphs into basic opeartions, including permutation and selection-multiplication.

To construct graph convolution over sub-graphs,  $\pp_C$ and $\pp_i$ collaboratively execute the protocols.
For each subgraph, each party $\pp_i$  owns the node features $\Xsf_i$  and $\pp_C$ knows the internal events known by $\pp_i$. $\adjmat_{ij}$ for $i\neq j$ corresponds to cross-organization events between $\pp_i$ and $\pp_j$.
In \system's implementation,  a new type of sparse tensor is defined to support the MPC version of permutation and selection-multiplication.
Then,  $\pp_C$ and $\pp_i$ can execute $\Pi_\mathrm{OP}$ and $\Pi_\mathrm{OSM}$ in order to privately represent the original graph topology.
Accordingly, each pair of parties execute $\Pi_{\mathrm{SMM}}$ to perform the private computation over sub-graphs.
 $\Pi_{\mathrm{SMM}}$ takes a sparse matrix $\adjmat_{ij} $ from $\pp_C$ and a dense matrix $\Xsf_i$ from $\pp_i$.
Each pair of $\Pi_{\mathrm{SMM}}$ generates a secret share $\l \adjmat \Xsf \r$  without leaking $\adjmat$ or $\Xsf$.
After all pairs of parties finish the protocol execution, composing the results of all pairs of $\Pi_{\mathrm{SMM}}$ can recover the original graph topology.
To pass the graph convolution result into GNN, $\pp_C$ and $\pp_i$ perform share conversion to $N$-party shares.

\section{Sigmoid approximation details}\label{app:sigmoid}
For $L=-4.65$ and $R=5.0$, \system maps a shared input to the Chebyshev domain as
\[
 \langle t\rangle=\frac{2\langle x\rangle-(L+R)}{R-L}
\]
and evaluates the degree-9 approximation
\[
 \sigma(x)\approx\sum_{k=0}^{9}c_kT_k(t)
\]
with the Clenshaw recurrence shown in Algorithm~\ref{alg:chebyshev-sigmoid}. The coefficients $c_k$ are public, so multiplication by a coefficient is local; only products between secret-shared values invoke secure multiplication. Inputs below $L$ are mapped to zero and inputs above $R$ to one. The two comparisons are stacked into one sign-test invocation, after which the in-range approximation and upper-tail bit are combined into the output. 

\begin{algorithm}[t!]
\caption{Our Private Sigmoid Approximation $\Pi_\mathrm{sigmoid}$}\label{alg:chebyshev-sigmoid}
\begin{flushleft}
The parties hold a secret-shared tensor $\l X\r$. 
Let $L=-4.65$, $R=5.0$, and let $\{c_k\}_{k=0}^{9}$ be the public Chebyshev coefficients fitted offline on $[L,R]$. \\
\end{flushleft}
\begin{algorithmic}[1]

\State $\l T\r \leftarrow \frac{2}{R-L}\cdot \l X\r - \frac{L+R}{R-L}$ 
\Comment{Map $[L,R]$ to $[-1,1]$}

\State $\l B_{10}\r \leftarrow 0$, $\l B_{11}\r \leftarrow 0$.

\For{$k=9\cdots 1$}
    \State $\l B_k\r \leftarrow 2\cdot \Pi_{\mathrm{Mult}}(\l T\r,\l B_{k+1}\r) - \l B_{k+2}\r + c_k$
    \Comment{Clenshaw recurrence}
\EndFor

\State $\l A\r \leftarrow \Pi_{\mathrm{Mult}}(\l T\r,\l B_1\r) - \l B_2\r + c_0$
\Comment{Chebyshev approximation}

\State $\l \mathsf{below} \r \leftarrow \Pi_{<0}(\l X \r - L)$.
\Comment{Extract the sign}

\State $\l \mathsf{above} \r \leftarrow \Pi_{<0}(R - \l X \r)$.
\Comment{Extract the sign}

\State $\l \mathsf{in}\r \leftarrow 1-\l \mathsf{below}\r-\l \mathsf{above}\r$.

\State $\l Y\r \leftarrow \Pi_{\mathrm{Mult}}(\l A\r,\l \mathsf{in}\r) + \l \mathsf{above}\r$.
\Comment{Saturate outside $[L,R]$}

\State\Return $\l Y\r$

\end{algorithmic}
\end{algorithm}
 
\begin{figure}[t]
  \centering
%
    \includegraphics[width=0.8\linewidth]{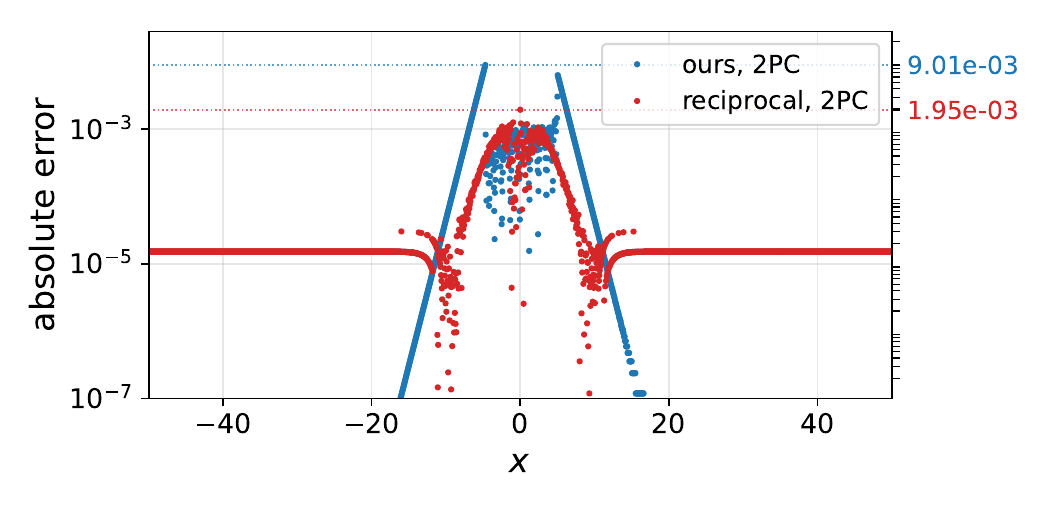}
  \hfill
    \includegraphics[width=0.8\linewidth]{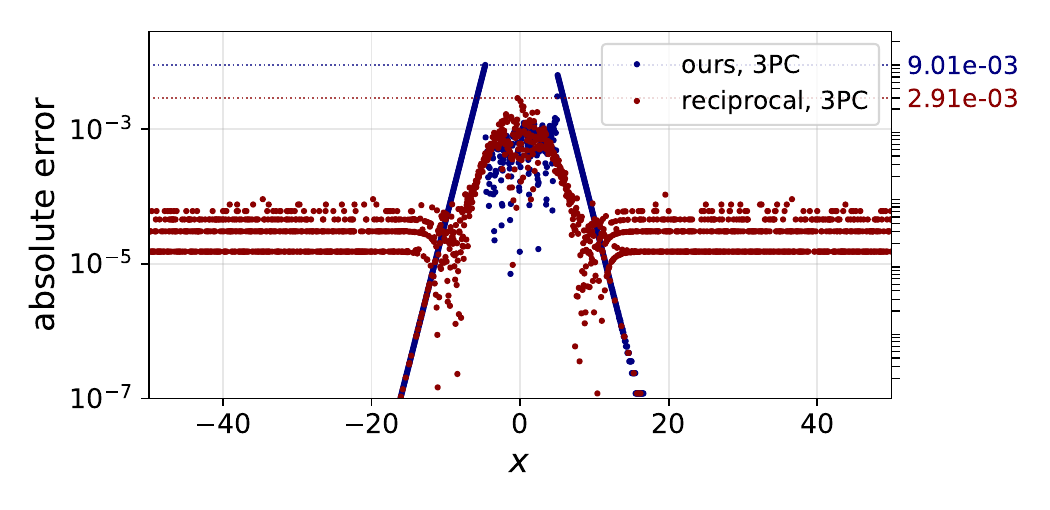}

  \caption{Sigmoid error comparison between the reciprocal baseline and our method under 2PC and 3PC.}
  \label{fig:sigmoid-error}
\end{figure}

\myparagraph{Sigmoid microbenchmark.}
We evaluate sigmoid on $2{,}048$ secret-shared inputs under the LAN setting. As shown in Table~\ref{tab:sigmoid-bench}, the proposed method reduces wall-clock time by 15.5--15.6\% and communication time by 17.8--20.2\% relative to CrypTen's reciprocal construction, while increasing communication volume by 53--57\%. The rounds in parentheses merge independent operations that can execute concurrently, whereas the reported unparenthesized values are the rounds observed in the implementation. Figure~\ref{fig:sigmoid-error} shows that our approximation has slightly higher error than the reciprocal baseline but remains below $10^{-2}$ over the evaluated range.

\begin{table}[t]
  \centering
  \caption{Sigmoid Microbenchmark on $n=2048$ Inputs}
  \label{tab:sigmoid-bench}
  \small
  \begin{adjustbox}{width=0.476\textwidth}
  \begin{tabular}{l l r r r r}
    \toprule
    Parties & Method & Wall (ms) & Rounds & Bytes (MiB) & Comm (ms) \\
    \midrule
    2PC & reciprocal & 147.3 & 23 & \textbf{1.47} & 107.6 \\
    2PC & ours & \textbf{124.4} & \textbf{18} (\textbf{10}) & 2.31 & \textbf{85.9} \\
    \midrule
    3PC & reciprocal & 379.2 & 58 & \textbf{4.30} & 322.3 \\
    3PC & ours & \textbf{320.5} & \textbf{47} (\textbf{32}) & 6.59 & \textbf{265.0} \\
    \bottomrule
  \end{tabular}
  \end{adjustbox}
\end{table}

\section{Multi-party Private GCN Training}
\label{app:training}
Algorithm \ref{alg:gcn_back} presents the protocol for one iteration of multi-party private GCN training in the horizontal partitioning setting. {$\Pi_{\mathrm{Mult}}$ and $\Pi_{\mathrm{mul}}$ perform secure matrix and elementwise multiplication, respectively. 
Security can be formalized and proved in the real/ideal-world paradigm as well similar to private GCN inference, which is described in Appendix~\ref{sec:security_analysis}.
\begin{algorithm}[htbp]
\caption{Multi-party Private GCN Training}\label{alg:gcn_back}

$\pp_i$ holds $A_{ii}, X_i$ for $i\in[n]$ and $\pp_C$ holds $A_{ij}$ for all $i\neq j \in[n]$. \\
\begin{algorithmic}[1]
\For{$j\in[n]$}
\State $\pp_C$ sets $\bar{A}_j = \text{Concat}(A_{ij})_{i\in[n],i\neq j}$.
\EndFor

\For{$l=0\cdots \mathbb{L}-1$} \Comment{Forward propagation as in Algorithm~\ref{alg:gcn}}
\For{$j\in[n]$}
\If{{$l=0$ and $X_j$ is local to $\pp_j$}}
\State {$\pp_j$ computes $H_{jj,l}=A_{jj}X_j$ in plaintext.}
\State {$\pp_j$ sets $\langle H_{jj}\rangle_l^n\leftarrow\mathrm{Share}^n(H_{jj,l})$.}
\State {$\pp_C$ and $\pp_j$ run $\langle\bar H_j\rangle_l\leftarrow\Pi_{\mathrm{SMM}}(\bar A_j,X_j)$.}
\Else
\If{{$l=0$}}
\State {Parties initialize $\langle X_j\rangle_0^n$ from local features.}
\EndIf
\State {All parties run $\langle X_j\rangle_l\gets\Pi_{\mathrm{Conv}}^{n\to2}(\langle X_j\rangle_l^n)$.}
\State $\pp_C$ and $\pp_j$ run $\langle \bar{H}_{j}\rangle_l\leftarrow \Pi_{\mathrm{SMM}}(\bar{A}_{j},\langle{X}_{j}\rangle_l)$.
\State $\pp_C$ and $\pp_j$ compute $\langle H_{jj}\rangle_l=$ {$\Pi_{\mathrm{SMM}}(A_{jj},\langle X_j\rangle_l)$}.
\State {$\pp_C$ runs $\langle H_{jj}\rangle_l^n\gets\Pi_{\mathrm{Conv}}(\langle H_{jj}\rangle_l)$.}
\EndIf
\State $\pp_C$ runs {$\langle\bar H_j\rangle_l^n\gets\Pi_{\mathrm{Conv}}(\langle\bar H_j\rangle_l)$}.
\State {$\pp_1,\ldots,\pp_n$} integrate $\langle H_{jj}\rangle_l^n$ as the $j$-th submatrix of $\langle\bar H_j\rangle_l^n$ to obtain $\langle H_j\rangle_l^n$.
\EndFor
\State $\langle{H}\rangle_l^n = \sum_{j\in[n]}\langle{H}_{j}\rangle_l^n$.
\State $\langle Z\rangle_l^n = \Pi_{\mathrm{Mult}}(\langle H\rangle_l^n,\langle W\rangle_l^n)$.
\If{$l\neq \mathbb{L}-1$}
\State $\langle X\rangle_{l+1}^n\leftarrow \Pi_\mathrm{ReLU}(\langle Z\rangle_l^n)$
\EndIf
\EndFor

\State {Compute $\langle dZ\rangle_{\mathbb{L}-1}^n$ from the logits and private labels.}
\For{$l=\mathbb{L}-1\cdots 0$} \Comment{Back propagation}
\If{$l\neq \mathbb{L}-1$}
\State $\langle dZ\rangle_l^n\leftarrow\Pi_{\mathrm{mul}}(\langle dX\rangle_{l+1}^n,\langle mask_{\mathrm{ReLU}}\rangle_l^n)$
\EndIf
\State $\langle dW\rangle_l^n=\Pi_{\mathrm{Mult}}(\langle H'\rangle_l^n,\langle dZ\rangle_l^n)$
\State $\langle dH\rangle_l^n=\Pi_{\mathrm{Mult}}(\langle dZ\rangle_l^n,\langle W'\rangle_l^n)$
\For{$j\in[n]$}
\State All parties run {$\langle dH\rangle_l\gets\Pi_{\mathrm{Conv}}^{n\to2}(\langle dH\rangle_l^n)$ for $(\pp_C,\pp_j)$.}
\State $\pp_C$ and $\pp_j$ integrate all submatrices except the $j$-th one of {$\langle dH\rangle_l$} to obtain $\langle d\bar H_j\rangle_l$.
\State $\pp_C$ and $\pp_j$ run $\langle dX_j\rangle_l\leftarrow\Pi_{\mathrm{SMM}}(\bar A'_j,\langle d\bar H_j\rangle_l)$.
\State $\pp_C$ and $\pp_j$ compute $\langle dX_j\rangle_l\leftarrow\langle dX_j\rangle_l+A'_{jj}\cdot\langle dH_{jj}\rangle_l$.
\State {$\pp_C$ runs $\langle dX_j\rangle_l^n\gets\Pi_{\mathrm{Conv}}(\langle dX_j\rangle_l)$.}
\EndFor
\EndFor
\State Update $\langle W\rangle_l$ based on $\langle dW\rangle_l$.
\end{algorithmic}
\end{algorithm}

\section{Security Proof} \label{sec:security_analysis}

We formalize the security of our multi-party GCN protocol under the standard real/ideal-world simulation paradigm. We assume static semi-honest adversaries that may control a subset of the computing parties but strictly follow the protocol specification. The ideal functionality of the GCN inference protocol is presented in Algorithm~\ref{alg:func_gcn}. An MPC protocol securely
computes an ideal functionality against semi-honest adversaries if for any semi-honest adversaries, their view
in the protocol and the outputs of all parties can be simulated
in an ideal world in which the simulator only interacts with the ideal functionality. 

\begin{algorithm}[t]
\caption{Ideal Functionality $\mathcal{F}_{\mathrm{GCN}}$ of Multi-party Private GCN Inference}
\label{alg:func_gcn}
\textbf{Input}: $A_{ii}, X_i$ from $\pp_i$ for $i\in[n]$, $A_{ij}$ from $\pp_C$ for all $i\neq j \in[n]$, $n$-party shares of $W_l$ for $l=0,\ldots,\mathbb{L}-1$ from all parties. 
\begin{algorithmic}[1]
\State Compute $A$ by concatenating all sub-matrices $A_{i,j}$ for $i,j\in[n]$.
\State Compute $X_0$ by concatenating all sub-matrices $X_i$.
\State Reconstruct $W_l$ for $l=0,\ldots,\mathbb{L}-1$. 
\For{$l = 0 \cdots \mathbb{L}-1$}
    \State Compute $H_l = A\cdot X_l$
    \State Compute $Z_l=H_l\cdot W_l$

    \If{$l \neq \mathbb{L}-1$}
        \State Compute $X_{l+1}=\mathrm{ReLU}(Z_l)$
    \Else
        \State Compute $X_\mathbb{L} = Z_l$
    \EndIf
\EndFor

\State Share $X_\mathbb{L}$ to $n$ parties
\end{algorithmic}
\end{algorithm}

\begin{theorem}[Security of Multi-party GCN]
\label{thm:sec_gcn}
The multi-party private GCN inference protocol in Algorithm~\ref{alg:gcn} securely realizes the ideal functionality $\mathcal{F}_{\mathrm{GCN}}$ against a static semi-honest adversary that corrupts up to $n-1$ parties of $\{\pp_1, \pp_2, \ldots, \pp_n\}$, or corrupts $\pp_C$.
\end{theorem}

\emph{Proof Sketch.} The security can be proven in a hybrid model with ideal access to the  functionalities of sub-protocols defined in Section~\ref{subsec:mpc-prelim}, following the modular composition theorem of~\cite{canetti2000security}. We sketch the proof below. 

Hybrid $H_0$: this is the actual execution of $\Pi_{\mathrm{GCN}}$ in Algorithm~\ref{alg:gcn}. 

Hybrid $H_1$: instead of running sub-protocols of $\Pi_\mathrm{SMM}$, $\Pi_\mathrm{Conv}$, $\Pi_\mathrm{Mult}$, $\Pi_\mathrm{ReLU}$, parties interacts with their ideal functionalities $\mathcal{F}_\mathrm{SMM}$, $\mathcal{F}_\mathrm{Conv}$, $\mathcal{F}_\mathrm{Mult}$, $\mathcal{F}_\mathrm{ReLU}$. As these sub-protocols securely realize the ideal functionalities, $H_0$ and $H_1$ are indistinguishable. 

Hybrid $H_2$: this is the ideal functionality of $\mathcal{F}_\mathrm{GCN}$. To simulate the view of the adversary, a simulator $\mathcal{S}$ submits the corrupted parties' inputs to the functionality and receives the final output of $X_\mathbb{L}$. When $\pp_C$ is corrupted, $\mathcal{S}$ sends a random share to $\mathcal{A}$ for $X_i$ held by $\pp_i$. In subsequent steps, for the output of the ideal functionality of each sub-protocol, $\mathcal{S}$ samples random shares and sends them to $\mathcal{A}$. In the last step, $\mathcal{S}$ adjusts the honest parties' shares such that the recovered result is the same $X_\mathbb{L}$ received from $\mathcal{F}_\mathrm{GCN}$. By the perfect secrecy of the secret sharing schemes, the adversary's view is indistinguishable from $H_1$. Similar arguments can be made when the adversary corrupts up to $n-1$ parties of $\{\pp_1, \pp_2, \ldots, \pp_n\}$.

\section{Experimental Details}
\label{app:experiments}


\subsection{Dataset statistics}
\label{app:dataset}

Table~\ref{tab:datasets} summarizes the evaluated datasets. They cover both static node and temporal edge GAD: the node graphs span 8,405--203,769 nodes and 168,016--519,000 edges, while the temporal datasets contain 9--11 snapshots. 

\begin{table}[t]
\centering
\caption{Evaluation Datasets}
\label{tab:datasets}
\begin{tabular}{c|c|c|c}
\noalign{\hrule height 1.2pt}
\multicolumn{4}{c}{\textbf{Node Classification Datasets}} \\
\hline
 & Features & Nodes & Edges \\
\hline
Weibo & 400 & 8,405 & 407,963 \\
Reddit & 64 & 10,984 & 168,016 \\
Tolokers & 10 & 11,758 & 519,000 \\
Elliptic & 166 & 203,769 & 234,355 \\
\noalign{\hrule height 1.2pt}
\multicolumn{4}{c}{\textbf{Edge Classification Datasets}} \\
\hline
 & Snapshots & Nodes & Edges \\
\hline
Enron10 & 11 & 184 & 115--266 \\
COLAB & 10 & 315 & 165--308 \\
FB & 9 & 663 & 844--1,068 \\
\hline
\end{tabular}
\end{table}

\subsection{Experimental Results for Private Inference }\label{app:inference}
The inference communications and time for node classification models are shown in Figure \ref{fig:test_gad_comms} and \ref{fig:test_gad_time}. Results show the same ordering as training. For edge classification the inference communications and time are presented in \ref{fig:val_euler_comms} and \ref{fig:val_euler_time}. Horizontal runtime grows faster and is over 4 times slower than vertical inference at $n=10$. Table \ref{tab:cpugpu_inference_time} compares the inference time on CPU and GPU. As $n$ increases, the GPU speedup decreases under horizontal partitioning but generally increases under vertical partitioning.
\begin{figure*}[htbp]
\subfloat[GCN Horizontal Split]{
		\includegraphics[width = 4.2cm]{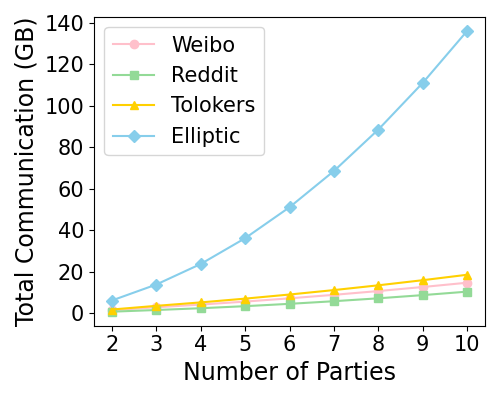}
		\label{fig:test_H_gcn_comms}
		}
\subfloat[GCN Vertical Split]{
		\includegraphics[width = 4.2cm]{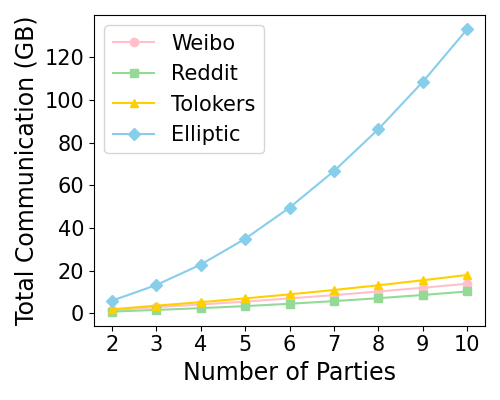}
		\label{fig:test_V_gcn_comms}
		}
\subfloat[GIN Horizontal Split]{
		\includegraphics[width = 4.2cm]{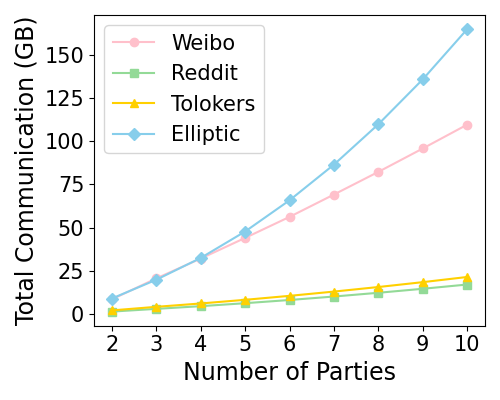}
		\label{fig:test_H_gin_comms}
		}
\subfloat[GIN Vertical Split]{
		\includegraphics[width = 4.2cm]{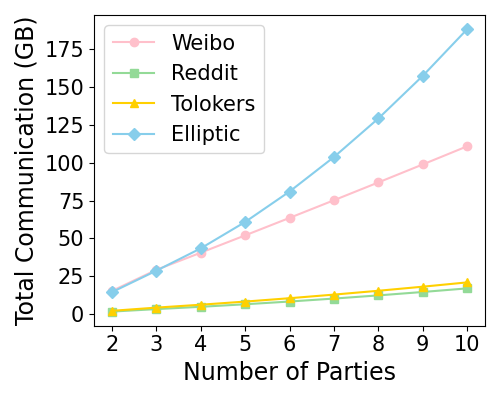}
		\label{fig:test_V_gin_comms}
		} 
\caption{Inference Communications of Node Classification Models}
        \label{fig:test_gad_comms}
\end{figure*}

\begin{figure*}[htbp]
\subfloat[GCN Horizontal Split]{
		\includegraphics[width = 4.2cm]{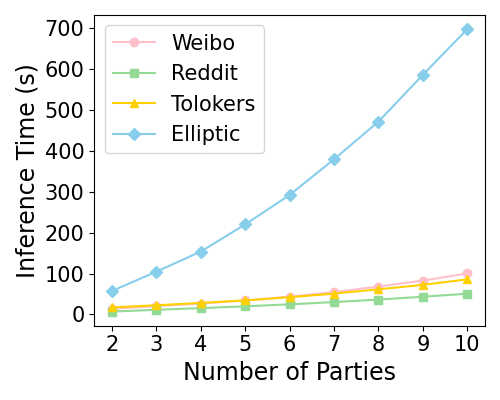}
		\label{fig:test_H_gcn_times}
		}
\subfloat[GCN Vertical Split]{
		\includegraphics[width = 4.2cm]{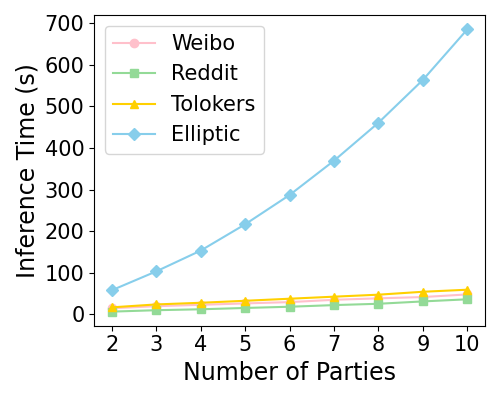}
		\label{fig:test_V_gcn_times}
		}
\subfloat[GIN Horizontal Split]{
		\includegraphics[width = 4.2cm]{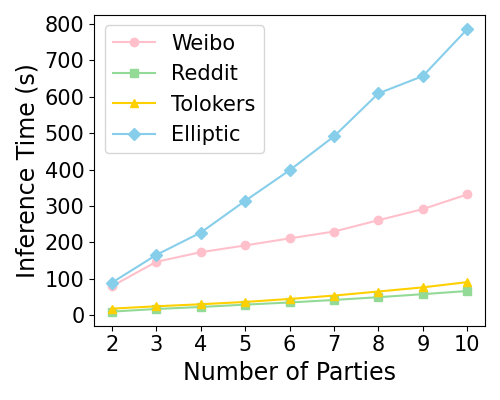}
		\label{fig:test_H_gin_times}
		}
\subfloat[GIN Vertical Split]{
		\includegraphics[width = 4.2cm]{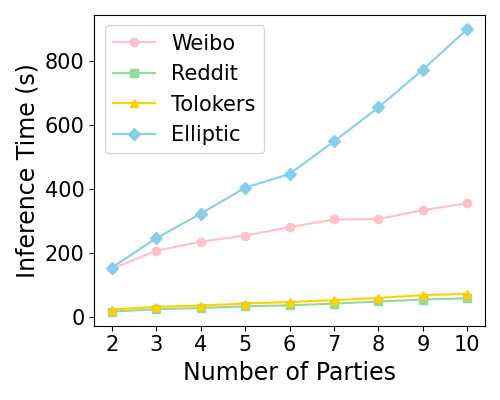}
		\label{fig:test_V_gin_times}
		} 
\caption{Inference Time of Node Classification Models on CPU}
        \label{fig:test_gad_time}
\end{figure*}

\begin{figure}[htbp]
\subfloat[GCN-RNN Horizontal Split]{
		\includegraphics[width = 4.2cm]{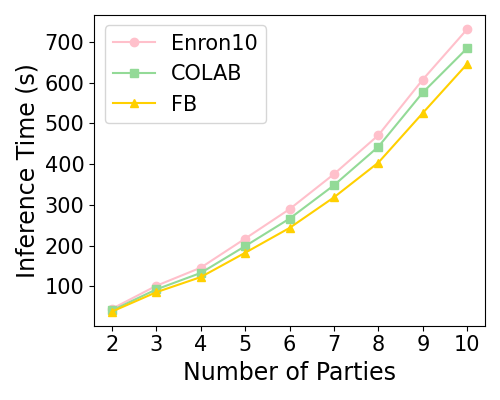}
		\label{fig:val_H_euler_times}
		}
\subfloat[GCN-RNN Vertical Split]{
		\includegraphics[width = 4.2cm]{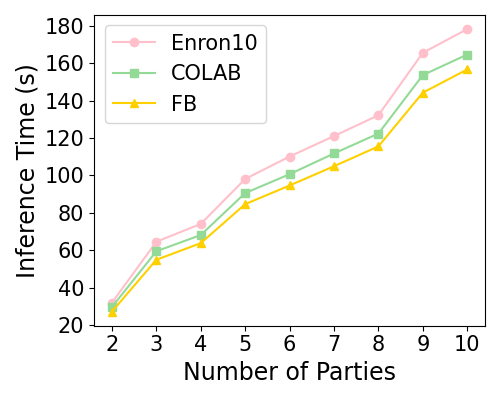}
		\label{fig:val_V_euler_times}
		}
\caption{Inference Time of Edge Classification Models on GPU}
        \label{fig:val_euler_time}
\end{figure}

\begin{figure}[htbp]
\subfloat[GCN-RNN Horizontal Split]{
		\includegraphics[width = 4.2cm]{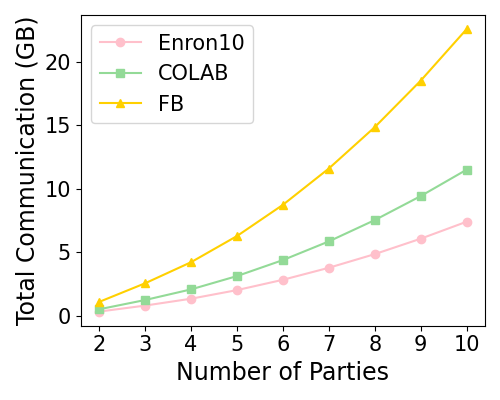}
		\label{fig:val_H_euler_gcn_comms}
		}
\subfloat[GCN-RNN Vertical Split]{
		\includegraphics[width = 4.2cm]{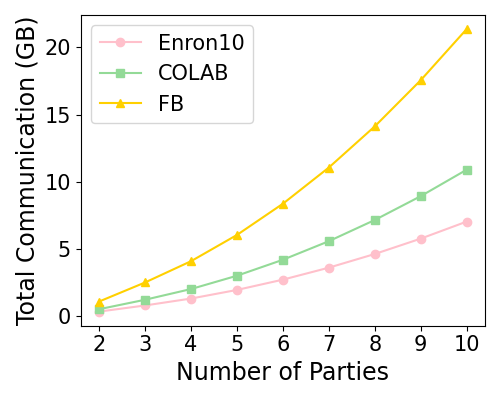}
		\label{fig:val_V_euler_gcn_comms}
		}
\caption{Inference Communications of Edge Classification Models}
        \label{fig:val_euler_comms}
\end{figure}

\begin{table}[htbp]
\small
    \caption{CPU and GPU Inference Time Comparison}\label{tab:cpugpu_inference_time}
    \centering
    \setlength\tabcolsep{3pt}
    \begin{adjustbox}{width=0.476\textwidth}
    \begin{tabular}{c|c|ccccccccc}
    \toprule[1pt]  &   Split   &  $n=2$ &  $n=3$ &  $n=4$ &  $n=5$ &  $n=6$ &  $n=7$ &  $n=8$ &  $n=9$ &  $n=10$\\
    \cmidrule[1pt]{1-11}
    \multirow{2}{*}{GPU}
&   H & 5.06 & 8.42 & 12.30 & 17.42 & 24.00 & 31.69 & 41.48 & 53.01 & 65.91  \\
&   V & 4.13 & 5.40 & 6.13 & 7.03 & 7.86 & 8.39 & 9.35 & 10.16 & 11.11  \\
    \cmidrule[1pt]{1-11}
    \multirow{2}{*}{CPU}
&   H & 13.45 & 20.56 & 26.73 & 34.39 & 43.61 & 54.80 & 68.36 & 82.75 & 100.42  \\
&   V & 14.87 & 19.82 & 23.16 & 26.52 & 29.65 & 35.16 & 38.72 & 41.79 & 48.10  \\
    \bottomrule
    \end{tabular}
    \end{adjustbox}
\end{table}


\subsection{Additional communication and running time results}\label{app:scalability}

\begin{figure*}[t]
\centering
\subfloat[GCN Horizontal partitioning]{
		\includegraphics[width = 4.2cm]{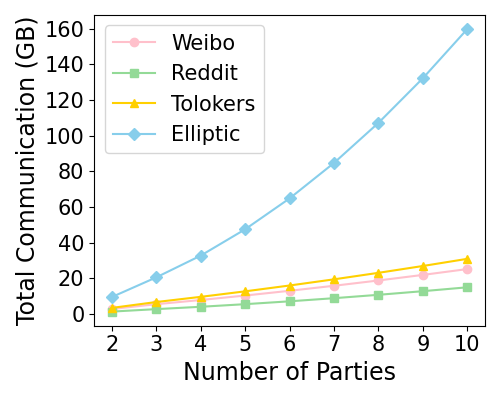}
		\label{fig:H_gcn_comms}
		}
\subfloat[GCN Vertical partitioning]{
		\includegraphics[width = 4.2cm]{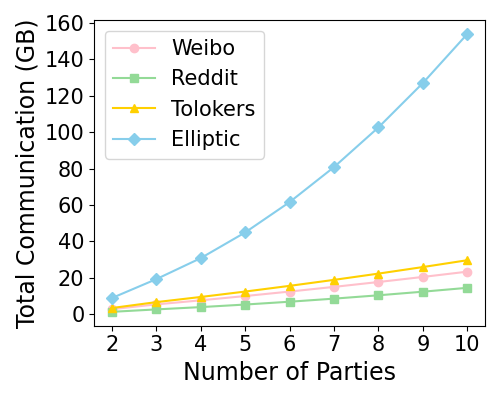}
		\label{fig:V_gcn_comms}
		}
\subfloat[GIN Horizontal partitioning]{
		\includegraphics[width = 4.2cm]{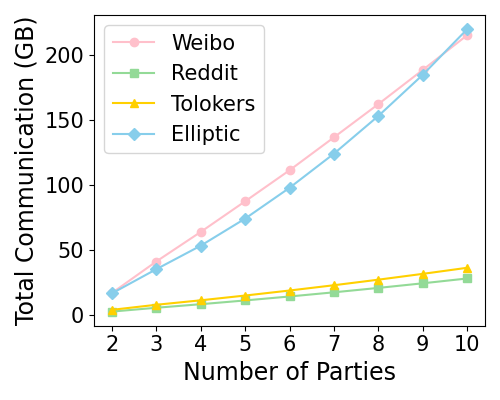}
		\label{fig:H_gin_comms}
		}
\subfloat[GIN Vertical partitioning]{
		\includegraphics[width = 4.2cm]{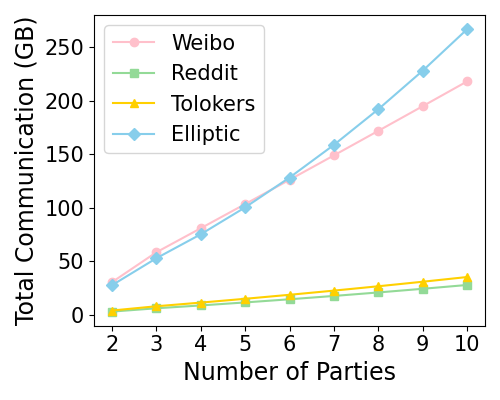}
		\label{fig:V_gin_comms}
		} 
\caption{Per Epoch Training Communications of Node Classification Models}
        \label{fig:gad_comms}
\end{figure*}

Figure~\ref{fig:gad_comms} gives the complete node-GAD training communication curves summarized in Section~\ref{subsec:exp_comm}. Traffic increases with the number of regular holders, and GIN's additional post-aggregation MLP operations make it more communication-intensive than GCN on the evaluated workloads.

\begin{figure}[htbp]
\centering
\subfloat[GCN-RNN Horizontal partitioning]{
		\includegraphics[width = 4.2cm]{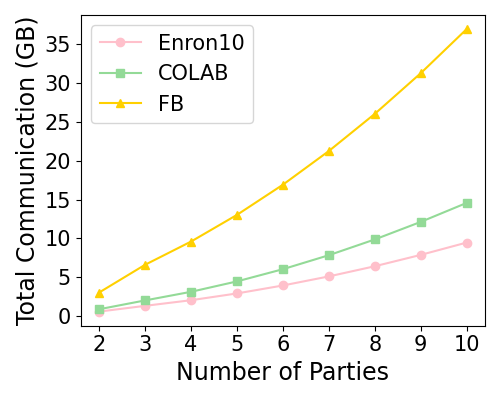}
		\label{fig:H_euler_gcn_comms}
		}
\subfloat[GCN-RNN Vertical partitioning]{
		\includegraphics[width = 4.2cm]{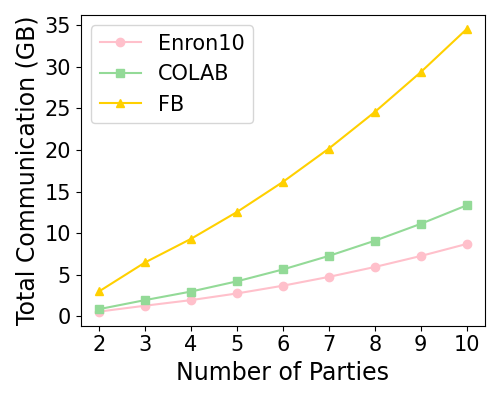}
		\label{fig:V_euler_gcn_comms}
		}
\caption{Per Epoch Training Communications of Edge Classification Models}
        \label{fig:euler_comms}
\end{figure}

\begin{figure}[htbp]
\centering
\subfloat[GCN-RNN Horizontal partitioning]{
		\includegraphics[width = 4.2cm]{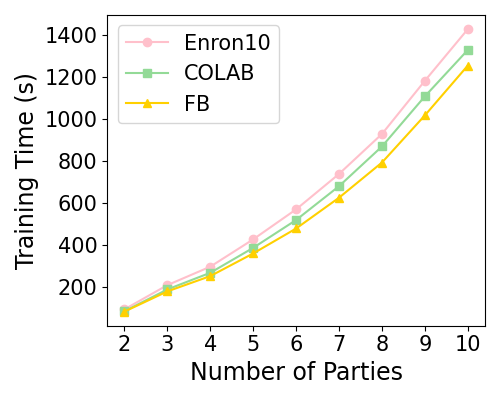}
		\label{fig:H_euler_times}
		}
\subfloat[GCN-RNN Vertical partitioning]{
		\includegraphics[width = 4.2cm]{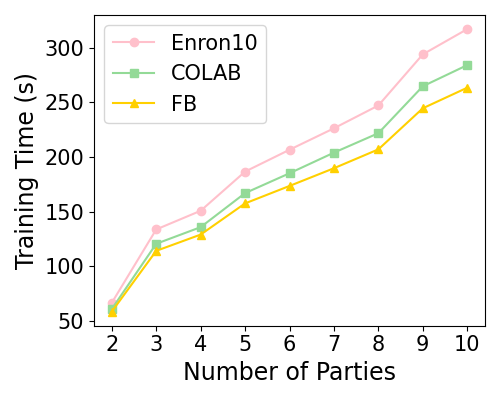}
		\label{fig:V_euler_times}
		}

\caption{Per Epoch Training Time of Edge Classification Models on GPU}
        \label{fig:euler_time}
\end{figure}

Figure~\ref{fig:euler_comms} and \ref{fig:euler_time} reports the corresponding temporal-edge results. Horizontal partitioning becomes more expensive as additional cross-holder adjacency blocks are processed, while vertical partitioning reuses the adjacency held by $\pp_C$ across feature blocks. The runtime for the two partitioning modes diverges as $n$ increases.

\begin{table}[t]
\small
    \caption{CPU and GPU Training Time Comparison}\label{tab:cpugpu_training_time}
    \centering
    \setlength\tabcolsep{3pt}
    \begin{adjustbox}{width=0.476\textwidth}
    \begin{tabular}{c|c|ccccccccc}
    \toprule[1pt]  &   Split   &  $n=2$ &  $n=3$ &  $n=4$ &  $n=5$ &  $n=6$ &  $n=7$ &  $n=8$ &  $n=9$ &  $n=10$\\
    \cmidrule[1pt]{1-11}
    \multirow{2}{*}{GPU}
&   H & 14.07 & 22.56 & 30.45 & 41.11 & 54.68 & 70.32 & 89.97 & 113.57 & 139.63  \\
&   V & 12.38 & 16.61 & 18.40 & 20.39 & 21.95 & 24.05 & 25.39 & 27.35 & 29.84  \\
    \cmidrule[1pt]{1-11}
    \multirow{2}{*}{CPU}
&   H & 30.83 & 47.14 & 58.90 & 73.22 & 90.83 & 112.18 & 138.32 & 164.94 & 198.12  \\
&   V & 32.97 & 45.76 & 51.20 & 58.16 & 63.80 & 72.79 & 79.23 & 84.91 & 93.16  \\
    \bottomrule
    \end{tabular}
    \end{adjustbox}
\end{table}

Table~\ref{tab:cpugpu_training_time} gives the Weibo-GCN measurements of GPU training speedup. The horizontal GPU speedup decreases from 2.19$\times$ to 1.42$\times$ as $n$ grows from 2 to 10, whereas the vertical speedup increases from 2.66$\times$ to 3.12$\times$. The GPU benefit is larger under vertical partitioning and less under horizontal setting.

\begin{figure}[htbp]
\centering
\subfloat[GCN Overhead]{
		\includegraphics[width = 4.1cm]{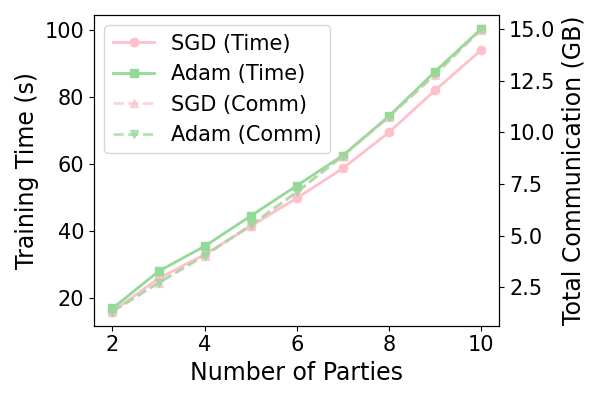}
		\label{fig:inprivate_reddit_H_train_dual}
		}
\subfloat[GCN-RNN Overhead]{
		\includegraphics[width = 4.1cm]{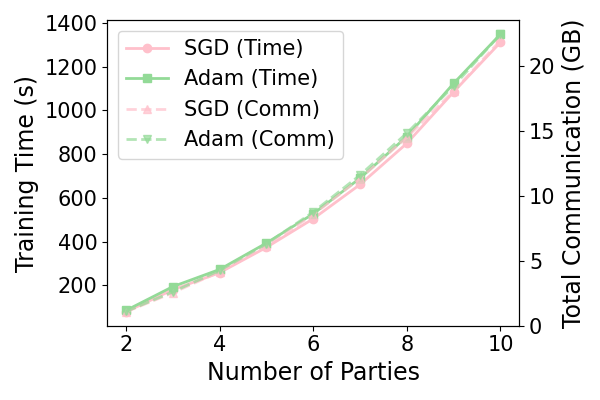}
		\label{fig:inprivate_dblp_H_train_dual}
		}

\caption{Training Overhead Comparison of Adam with Proposed Sigmoid}
        \label{fig:inprivate_train}
\end{figure} 

Figure~\ref{fig:inprivate_train} gives the measurements summarized by the private-Adam overhead. The Adam and SGD curves remain nearly parallel from $n=2$ to $n=10$ on both workloads. Thus, private Adam preserves the party-scaling behavior of SGD rather than introducing an overhead that grows disproportionately with $n$.

\subsection{Comparison with Crypten}\label{app:dense}
Figure \ref{fig:dense_gcn} and \ref{fig:inf_dense_gcn} compare the GCN training and inference overhead between \system and CrypTen. The results are evaluated using Reddit dataset under vertical partitioning. The sparse-execution advantage discussed in Section~\ref{subsec:compare} also holds for inference.

\begin{figure}[htbp]
\subfloat[Inference Communication]{
		\includegraphics[width = 4.1cm]{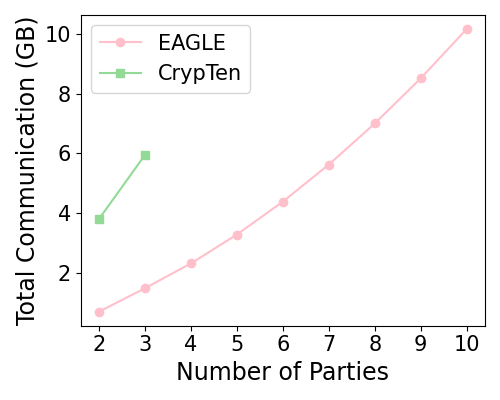}
		\label{fig:dense_val_V_gcn_comms}
		}
\subfloat[Inference Time]{
		\includegraphics[width = 4.1cm]{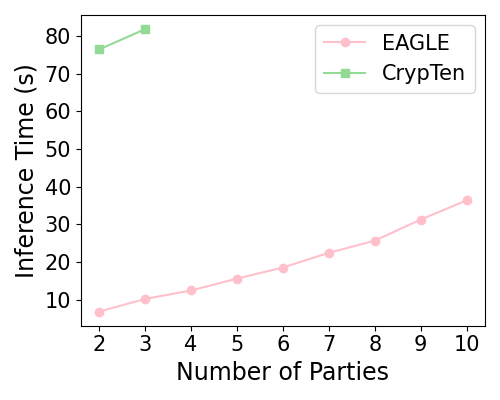}
		\label{fig:dense_val_V_gcn_times}
		}
\caption{Inference Comparison Between \system and CrypTen}
        \label{fig:inf_dense_gcn}
\end{figure}


\begin{table}[t]
\small
    \caption{Accuracy for GCN}\label{tab:baseline_acc}
    \centering
    \setlength\tabcolsep{5pt}
    \begin{tabular}{c|c|c|c|c|c}
    \toprule[1pt]    & \textbf{Dataset}   &  $n=2$ &  $n=3$ &  $n=4$ &  $n=5$\\
    \cmidrule[1pt]{1-6}
    \multirow{3}{*}{Vertical} &
   \textbf{Cora} & 85.78 & 85.85 & 85.85 & 85.48  \\
   &\textbf{CiteSeer} & 74.01 & 74.36 & 74.16 & 73.96  \\
   &\textbf{PubMed} & 85.30 & 85.04 & 85.29 & 85.22  \\
   \cmidrule[1pt]{1-6}
   \multirow{3}{*}{Horizontal}&
   \textbf{Cora} & 86.09 & 86.09 & 86.46 & 85.60  \\
   &\textbf{CiteSeer} & 74.31 & 74.11 & 74.06 & 74.06  \\
   &\textbf{PubMed} & 85.39 & 85.29 & 85.18 & 84.84  \\
   \cmidrule[1pt]{1-6}
   \multirow{3}{*}{CoGNN}&
    \textbf{Cora} & 85.87 & 86.00 & 85.01 & 87.11  \\
   &\textbf{CiteSeer} & 74.30 & 75.86 & 74.20 & 72.50 \\
   &\textbf{PubMed} & 85.11 & 84.35 & 84.48 & 83.14 \\
    \bottomrule
    \end{tabular}
\end{table}
\subsection{Comparison with CoGNN}\label{app:cognn}
\subsection{Comparison with CoGNN}\label{app:cognn}
Table ~\ref{tab:baseline_training_time} gives representative training-time and communication measurements from the original protocol comparison. The security assumptions differ, as discussed in Section~\ref{subsec:compare}.


\begin{table}[htbp]
\small
    \caption{Per Epoch Training Time (s) for GCN}\label{tab:baseline_training_time}
    \centering
    \setlength\tabcolsep{5pt}
    \begin{tabular}{c|c|c|c|c|c}
    \toprule[1pt]    & \textbf{Dataset}   &  $n=2$ &  $n=3$ &  $n=4$ &  $n=5$\\
    \cmidrule[1pt]{1-6}
    \multirow{3}{*}{Vertical} &
   \textbf{Cora} & 4.88 & 6.09 & 7.34 & 8.77  \\
   &\textbf{CiteSeer} & 5.93 & 7.95 & 9.43 & 11.27  \\
   &\textbf{PubMed} & 9.32 & 11.97 & 14.16 & 16.79  \\
   \cmidrule[1pt]{1-6}
    \multirow{3}{*}{Horizontal} &
   \textbf{Cora} & 6.25 & 9.60 & 13.42 & 19.03  \\
   &\textbf{CiteSeer} & 7.45 & 11.52 & 15.72 & 21.87  \\
   &\textbf{PubMed} & 10.50 & 14.64 & 27.66 & 49.80  \\
   \cmidrule[1pt]{1-6}
    \multirow{3}{*}{CoGNN} &
   \textbf{Cora} & 20.95 & 24.02 & 26.70 & 29.06   \\
   &\textbf{CiteSeer} & 36.09 & 42.61 & 49.98 & 56.39   \\
   &\textbf{PubMed} & 48.44 & 56.94 & 65.58 & 73.80    \\
    \bottomrule
    \end{tabular}
\end{table}


\begin{table}[htbp]
\small
    \caption{Per Epoch Training Communication (GB) for GCN}\label{tab:baseline_training_comm}
    \centering
    \setlength\tabcolsep{5pt}
    \begin{tabular}{c|c|c|c|c|c}
    \toprule[1pt]  &   \textbf{Dataset}   &  $n=2$ &  $n=3$ &  $n=4$ &  $n=5$\\
    \cmidrule[1pt]{1-6}
    \multirow{3}{*}{Vertical} &
   \textbf{Cora} & 0.26 & 0.53 & 0.75 & 1.01  \\
   &\textbf{CiteSeer} & 0.60 & 1.22 & 1.70 & 2.22  \\
   &\textbf{PubMed} & 0.98 & 1.97 & 2.85 & 3.87  \\
   \cmidrule[1pt]{1-6}
    \multirow{3}{*}{Horizontal} &
   \textbf{Cora} & 0.26 & 0.55 & 0.79 & 1.06  \\
   &\textbf{CiteSeer} & 0.61 & 1.25 & 1.74 & 2.29  \\
   &\textbf{PubMed} & 1.02 & 2.08 & 3.07 & 4.23  \\
   \cmidrule[1pt]{1-6}
    \multirow{3}{*}{CoGNN} &
   \textbf{Cora} & 0.42 & 0.77 & 1.17 & 1.64   \\
   &\textbf{CiteSeer} & 0.67 & 1.16 & 1.73 & 2.41   \\
   &\textbf{PubMed} & 1.47 & 2.41 & 3.50 & 4.69    \\
    \bottomrule
    \end{tabular}
\end{table}

\subsection{WAN Setting Results}\label{app:wan}
Under WAN setting, Figure \ref{fig:wan_gad_time} and \ref{fig:wan_test_gad_time} show the training and inference time of node classification models. Compared with the LAN results, WAN execution has substantially higher runtime while preserving the trends. The partitioning effect is more significant for temporal edge GAD, where horizontal runtime grows much faster than vertical runtime at larger $n$.
\begin{figure*}[h]
\subfloat[GCN Horizontal Split]{
		\includegraphics[width = 4.2cm]{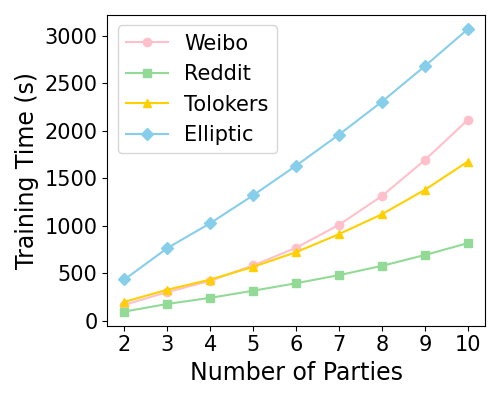}
		\label{fig:wan_H_gcn_times}
		}
\subfloat[GCN Vertical Split]{
		\includegraphics[width = 4.2cm]{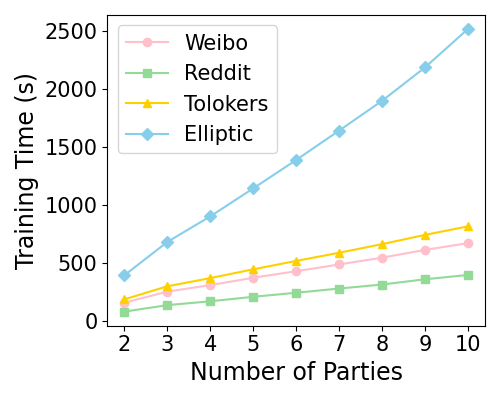}
		\label{fig:wan_V_gcn_times}
		}
\subfloat[GIN Horizontal Split]{
		\includegraphics[width = 4.2cm]{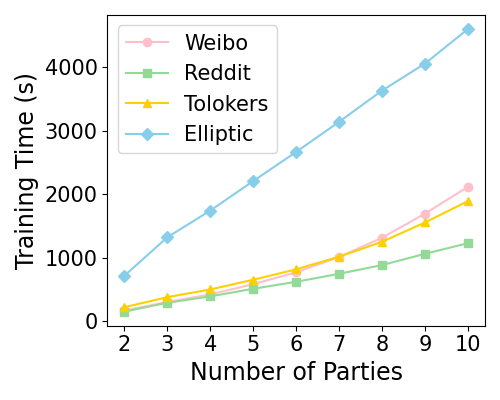}
		\label{fig:wan_H_gin_times}
		}
\subfloat[GIN Vertical Split]{
		\includegraphics[width = 4.2cm]{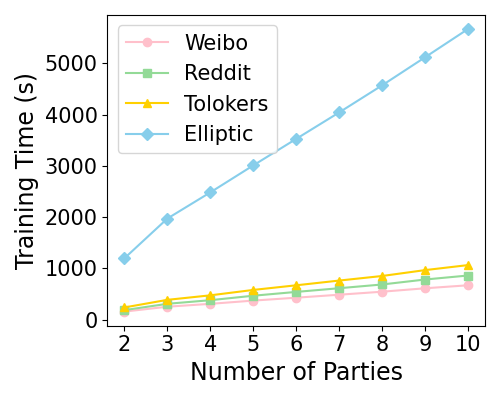}
		\label{fig:wan_V_gin_times}
		} 
\caption{WAN Per Epoch Training Time of Node Classification Models on CPU}
        \label{fig:wan_gad_time}
\end{figure*}

\begin{figure*}[h]
\subfloat[GCN Horizontal Split]{
		\includegraphics[width = 4.2cm]{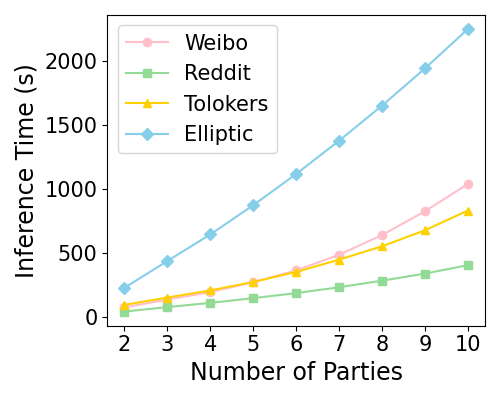}
		\label{fig:wan_test_H_gcn_times}
		}
\subfloat[GCN Vertical Split]{
		\includegraphics[width = 4.2cm]{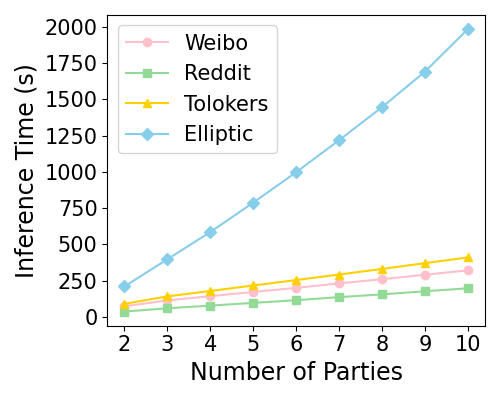}
		\label{fig:wan_test_V_gcn_times}
		}
\subfloat[GIN Horizontal Split]{
		\includegraphics[width = 4.2cm]{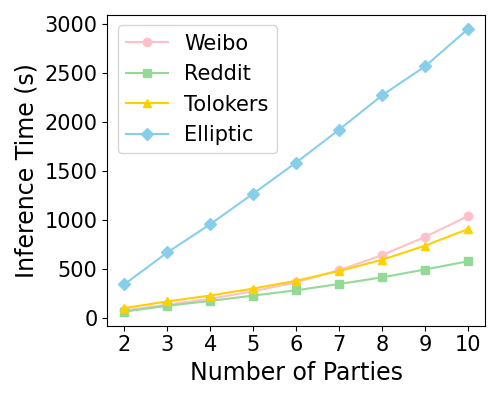}
		\label{fig:wan_test_H_gin_times}
		}
\subfloat[GIN Vertical Split]{
		\includegraphics[width = 4.2cm]{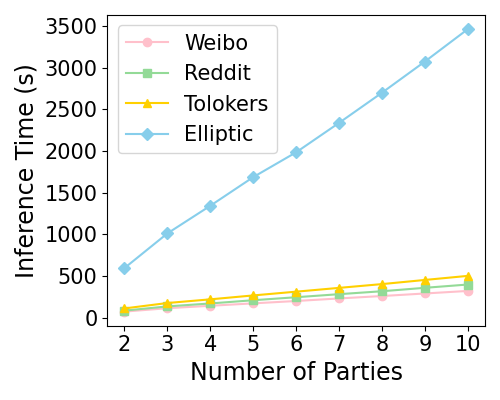}
		\label{fig:wan_test_V_gin_times}
		} 
\caption{WAN Inference Time of Node Classification Models on CPU}
        \label{fig:wan_test_gad_time}
\end{figure*}

\begin{figure}[h]
\subfloat[GCN-RNN Horizontal Split]{
		\includegraphics[width = 4.2cm]{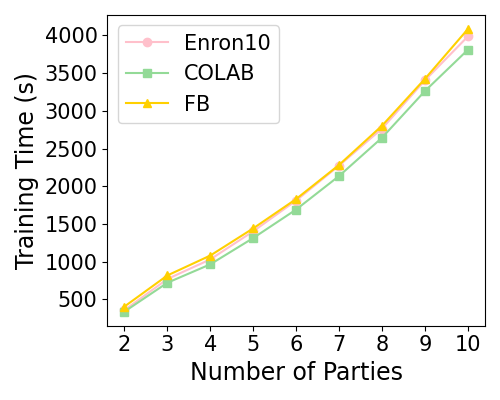}
		\label{fig:wan_H_euler_times}
		}
\subfloat[GCN-RNN Vertical Split]{
		\includegraphics[width = 4.2cm]{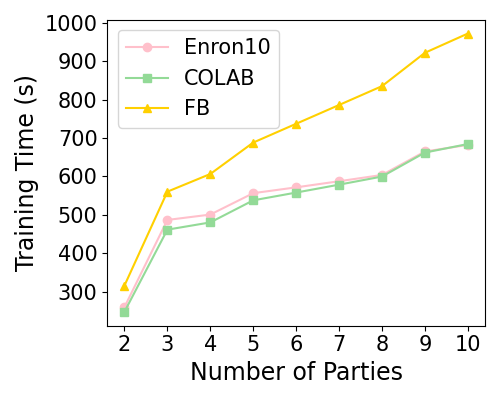}
		\label{fig:wan_V_euler_times}
		}

\caption{WAN Per Epoch Training Time of Edge Classification Models on GPU}
        \label{fig:wan_euler_time}
\end{figure}

\begin{figure}[htbp]
\subfloat[GCN-RNN Horizontal Split]{
		\includegraphics[width = 4.2cm]{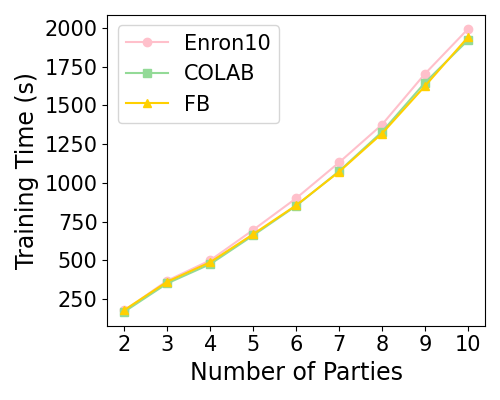}
		\label{fig:wan_val_H_euler_times}
		}
\subfloat[GCN-RNN Vertical Split]{
		\includegraphics[width = 4.2cm]{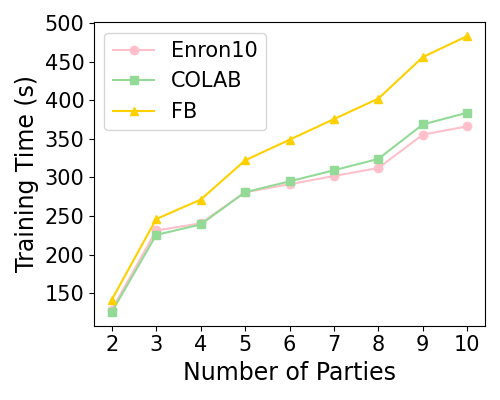}
		\label{fig:wan_val_V_euler_times}
		}
\caption{WAN Inference Time of Edge Classification Models on GPU}
        \label{fig:wan_val_euler_time}
\end{figure}
\section{Additional Experimental Measurements}\label{app:additional-measurements}
\subsection{Setup Costs}\label{app:setup-full}
Table~\ref{tab:setup-full} {reports setup times for GCN and GIN under vertical partitioning on LAN. For each dataset, setup time varies little as $n$ increases from 2 to 10. The topology owner decomposes the same graph locally in each case.}
The one-time setup traffic is equivalent to less than 1\% of the bytes exchanged in a single training epoch.
\begin{table*}[htbp]
\centering\small
\caption{{Setup Time (s) under Vertical Partitioning}}
\label{tab:setup-full}
\setlength{\tabcolsep}{6pt}
\begin{tabular}{@{}lrrrrrrrrr@{}}
\toprule
Dataset&$n=2$&$n=3$&$n=4$&$n=5$&$n=6$&$n=7$&$n=8$&$n=9$&$n=10$\\\midrule
Reddit&{25.9}&{26.0}&{25.6}&{25.7}&{25.7}&{26.1}&{26.5}&{26.2}&{26.1}\\
Tolokers&{94.3}&{93.8}&{92.4}&{92.7}&{92.2}&{96.7}&{93.3}&{92.3}&{95.3}\\
Weibo&{73.5}&{73.9}&{73.0}&{72.5}&{75.4}&{72.8}&{73.5}&{72.8}&{73.3}\\
Elliptic&{355.0}&{355.7}&{353.7}&{356.5}&{357.0}&{367.5}&{357.8}&{355.0}&{358.3}\\
\bottomrule
\end{tabular}
\end{table*}

\subsection{{Stability of GCN Accuracy}}\label{app:variance-full}\label{app:variance}
Table~\ref{tab:utility-variance-full} {reports the mean and standard deviation of GCN accuracy across runs for both partitioning settings. At fixed $n$, mean accuracy differs by at most 0.32 netween splits on each dataset.}

\begin{table*}[htbp]
\centering\small
\caption{GCN Accuracy (\%, Mean $\pm$ Standard Deviation)}
\label{tab:utility-variance-full}\label{tab:utility-variance}
\setlength{\tabcolsep}{6pt}
\begin{tabular}{@{}llrrrr@{}}
\toprule
Partition & Dataset & $n=2$ & $n=3$ & $n=4$ & $n=5$ \\
\midrule
Vertical & Cora
& $85.78\pm0.51$ & $86.03\pm0.25$ & $86.16\pm0.16$ & $85.98\pm0.43$ \\
& CiteSeer
& $73.92\pm0.35$ & $74.02\pm0.39$ & $74.17\pm0.30$ & $74.16\pm0.40$ \\
& PubMed
& $85.35\pm0.02$ & $85.42\pm0.10$ & $85.27\pm0.08$ & $85.28\pm0.07$ \\
\midrule
Horizontal & Cora
& $86.06\pm0.10$ & $85.71\pm0.18$ & $85.99\pm0.23$ & $86.15\pm0.10$ \\
& CiteSeer
& $74.06\pm0.20$ & $74.15\pm0.27$ & $73.90\pm0.28$ & $74.10\pm0.24$ \\
& PubMed
& $85.35\pm0.03$ & $85.30\pm0.09$ & $85.30\pm0.03$ & $85.27\pm0.07$ \\
\bottomrule
\end{tabular}
\end{table*}

\subsection{Component and Layer Profiles}\label{app:profile-full}
Tables~\ref{tab:profile-components-full}--\ref{tab:profile-horizontal-full} report component and layer shares of measured runtime and communication. All entries are percentages. Independently rounded entries are retained without normalization.
\begin{table*}[htbp]
\centering\small
\caption{Runtime and Communication Shares (\%) by Component}
\label{tab:profile-components-full}
\setlength{\tabcolsep}{6pt}
\begin{tabular}{@{}lllrrrrrrrrr@{}}
\toprule
Partition&Profile&Component&$n=2$&$n=3$&$n=4$&$n=5$&$n=6$&$n=7$&$n=8$&$n=9$&$n=10$\\\midrule
Vertical&Time&Sparse matmul&{37.4}&{25.7}&{18.8}&{14.4}&{11.5}&{9.4}&{7.9}&{6.8}&{5.9}\\
&&Dense matmul&{21.0}&{14.7}&{11.4}&{8.9}&{7.2}&{6.0}&{5.2}&{4.5}&{4.0}\\
&&Activation&{41.6}&{59.6}&{69.8}&{76.7}&{81.3}&{84.6}&{86.9}&{88.7}&{90.1}\\
\cmidrule(lr){2-12}
&Communication&Sparse matmul&{27.3}&{22.2}&{17.9}&{15.0}&{12.9}&{11.3}&{10.1}&{9.1}&{8.3}\\
&&Dense matmul&{11.3}&{8.2}&{6.2}&{5.1}&{4.3}&{3.7}&{3.3}&{2.9}&{2.6}\\
&&Activation&{61.4}&{69.6}&{75.9}&{79.9}&{82.8}&{85.0}&{86.6}&{88.0}&{89.1}\\
\midrule
Horizontal&Time&Sparse matmul&{35.4}&{26.2}&{17.9}&{14.7}&{12.3}&{10.6}&{9.2}&{8.4}&{7.6}\\
&&Dense matmul&{21.5}&{14.7}&{11.3}&{8.7}&{7.1}&{5.8}&{5.0}&{4.3}&{3.8}\\
&&Activation&{43.1}&{59.1}&{70.8}&{76.6}&{80.6}&{83.6}&{85.8}&{87.3}&{88.6}\\
\cmidrule(lr){2-12}
&Communication&Sparse matmul&{31.1}&{26.4}&{22.1}&{19.1}&{16.7}&{14.9}&{13.4}&{12.2}&{11.2}\\
&&Dense matmul&{10.7}&{7.8}&{5.9}&{4.8}&{4.1}&{3.5}&{3.1}&{2.8}&{2.6}\\
&&Activation&{58.2}&{65.8}&{72.0}&{76.1}&{79.2}&{81.6}&{83.5}&{85.0}&{86.2}\\
\bottomrule
\end{tabular}
\end{table*}
\begin{table*}[htbp]
\centering\small
\caption{Runtime and Communication Shares (\%) by Layer under Vertical Partitioning}
\label{tab:profile-vertical-full}
\setlength{\tabcolsep}{6pt}
\begin{tabular}{@{}lrrrrrrrrrr@{}}
\toprule
&\multicolumn{5}{c}{Time profile}&\multicolumn{5}{c}{Communication profile}\\
\cmidrule(lr){2-6}\cmidrule(lr){7-11}
$n$&Conv1 S&Conv1 D&Conv2 S&Conv2 D&ReLU&Conv1 S&Conv1 D&Conv2 S&Conv2 D&ReLU\\\midrule
2&{34.5}&{19.8}&{2.9}&{1.2}&{41.6}&{25.3}&{9.6}&{2.0}&{1.7}&{61.4}\\
3&{23.8}&{13.8}&{1.9}&{0.9}&{59.6}&{20.6}&{7.0}&{1.6}&{1.2}&{69.6}\\
4&{17.5}&{10.6}&{1.3}&{0.8}&{69.8}&{16.6}&{5.3}&{1.3}&{0.9}&{75.9}\\
5&{13.4}&{8.3}&{1.0}&{0.6}&{76.7}&{13.9}&{4.3}&{1.1}&{0.7}&{80.0}\\
6&{10.7}&{6.7}&{0.8}&{0.5}&{81.3}&{12.0}&{3.7}&{0.9}&{0.6}&{82.8}\\
7&{8.7}&{5.6}&{0.6}&{0.5}&{84.6}&{10.5}&{3.2}&{0.8}&{0.5}&{85.0}\\
8&{7.4}&{4.8}&{0.5}&{0.4}&{86.9}&{9.4}&{2.8}&{0.7}&{0.5}&{86.6}\\
9&{6.3}&{4.2}&{0.4}&{0.4}&{88.7}&{8.5}&{2.5}&{0.7}&{0.4}&{87.9}\\
10&{5.5}&{3.6}&{0.4}&{0.3}&{90.2}&{7.7}&{2.3}&{0.6}&{0.4}&{89.0}\\
\bottomrule
\multicolumn{11}{@{}l}{\footnotesize S and D denote sparse and dense matrix multiplication.}\\
\end{tabular}
\end{table*}
\begin{table*}[htbp]
\centering\small
\caption{Runtime and Communication Shares (\%) by Layer under Horizontal Partitioning}
\label{tab:profile-horizontal-full}
\setlength{\tabcolsep}{6pt}
\begin{tabular}{@{}lrrrrrrrrrr@{}}
\toprule
&\multicolumn{5}{c}{Time profile}&\multicolumn{5}{c}{Communication profile}\\
\cmidrule(lr){2-6}\cmidrule(lr){7-11}
$n$&Conv1 S&Conv1 D&Conv2 S&Conv2 D&ReLU&Conv1 S&Conv1 D&Conv2 S&Conv2 D&ReLU\\\midrule
2&{31.3}&{20.4}&{4.1}&{1.1}&{43.1}&{28.9}&{9.1}&{2.2}&{1.6}&{58.2}\\
3&{22.9}&{13.7}&{3.3}&{0.9}&{59.2}&{24.5}&{6.7}&{1.9}&{1.1}&{65.8}\\
4&{15.0}&{10.6}&{2.9}&{0.7}&{70.8}&{20.5}&{5.1}&{1.6}&{0.9}&{71.9}\\
5&{12.3}&{8.1}&{2.4}&{0.6}&{76.6}&{17.7}&{4.1}&{1.4}&{0.7}&{76.1}\\
6&{10.1}&{6.6}&{2.2}&{0.5}&{80.6}&{15.5}&{3.5}&{1.2}&{0.6}&{79.2}\\
7&{8.6}&{5.4}&{2.0}&{0.4}&{83.6}&{13.8}&{3.0}&{1.1}&{0.5}&{81.6}\\
8&{7.3}&{4.6}&{1.8}&{0.4}&{85.9}&{12.4}&{2.7}&{1.0}&{0.5}&{83.4}\\
9&{6.7}&{4.0}&{1.7}&{0.3}&{87.3}&{11.3}&{2.4}&{0.9}&{0.4}&{85.0}\\
10&{6.0}&{3.5}&{1.6}&{0.3}&{88.6}&{10.4}&{2.2}&{0.8}&{0.4}&{86.2}\\
\bottomrule
\multicolumn{11}{@{}l}{\footnotesize S and D denote sparse and dense matrix multiplication.}\\
\end{tabular}
\end{table*}

\clearpage
\end{document}